\documentclass[11pt]{article}
\usepackage[letterpaper,margin=1in]{geometry}
\usepackage[T1]{fontenc}
\usepackage{lmodern,microtype,amsmath,amssymb,amsthm,mathtools,aliascnt}
\usepackage[dvipsnames]{xcolor}
\usepackage{enumitem,graphicx,booktabs,tabularx,array}
\usepackage[most]{tcolorbox}
\usepackage{tikz}
\usetikzlibrary{arrows.meta,positioning,calc,fit,backgrounds}
\usepackage[colorlinks=true,citecolor=teal!65!black,linkcolor=black,urlcolor=teal!65!black,hypertexnames=false]{hyperref}
\usepackage[nameinlink,capitalize]{cleveref}
\usepackage{needspace}
\hypersetup{pdftitle={Exact Geometric Covering via Holes and Hypercliques}}
\usepackage{caption}
\setlist[itemize,enumerate]{itemsep=2pt,topsep=5pt,parsep=0pt}
\newtheorem{theorem}{Theorem}[section]
\newcommand{\sharedstatement}[2]{%
  \newaliascnt{#1}{theorem}%
  \newtheorem{#1}[#1]{#2}%
  \aliascntresetthe{#1}%
  \crefname{#1}{#2}{#2s}\Crefname{#1}{#2}{#2s}}
\sharedstatement{lemma}{Lemma}
\sharedstatement{proposition}{Proposition}
\sharedstatement{corollary}{Corollary}
\crefname{corollary}{Corollary}{Corollaries}\Crefname{corollary}{Corollary}{Corollaries}
\sharedstatement{claim}{Claim}
\theoremstyle{definition}
\sharedstatement{definition}{Definition}
\theoremstyle{remark}
\sharedstatement{remark}{Remark}
\newtheorem*{remark*}{Remark}
\usepackage{thmtools,thm-restate}
\newcommand{\OO}{\mathcal O}
\newcommand{\Os}{\mathcal O^*}

\newcommand{\F}{\mathcal F}
\newcommand{\R}{\mathbb R}

\newcommand{\poly}{\operatorname{poly}}
\newcommand{\aff}{\operatorname{aff}}

\newcommand{\PLC}{\textnormal{\textsc{Point Line Cover}}}

\definecolor{problemframe}{RGB}{96,145,158}
\definecolor{problemwash}{RGB}{247,251,252}
\newtcolorbox{problemstatement}[2][]{%
  enhanced,
  breakable,
  colback=problemwash,
  colframe=problemframe,
  boxrule=0.65pt,
  arc=1.5mm,
  left=3mm,right=3mm,top=5mm,bottom=2.8mm,
  before skip=13pt,after skip=11pt,
  fonttitle=\bfseries\normalsize,
  coltitle=black!85,
  title={#2},
  attach boxed title to top left={xshift=5mm,yshift=-\tcboxedtitleheight/2},
  boxed title style={
    colback=white,
    colframe=problemframe,
    boxrule=0.65pt,
    arc=1mm,
    left=2mm,right=2mm,top=0.8mm,bottom=0.8mm,
  },
  #1
}

\title{Exact Geometric Covering via Holes and Hypercliques} 
\author{%
  Fedor V. Fomin\thanks{University of Bergen, Norway.
    \texttt{fedor.fomin@uib.no}, \texttt{jqpeng0@foxmail.com}.}
  \and Junqiang Peng\footnotemark[1]
  \and Saket Saurabh\thanks{Institute of Mathematical Sciences, HBNI, Chennai, India, and Homi Bhabha National Institute, Mumbai, India.
    \texttt{saket@imsc.res.in}.}}
\date{}

\begin{document}
\pagenumbering{roman}
\maketitle

\begin{abstract}
How quickly can we cover \(n\) points by as few lines as possible?
Afshani, Berglin, van Duijn, and Sindahl Nielsen (SoCG 2016) gave a \(2^n\)-time algorithm for
\textsc{Point Line Cover} using polynomial space. We give deterministic
algorithms running in \(2^{7n/8+o(n)}\) time for real points and
\(2^{6n/7+o(n)}\) time for rational points, in any dimension \(d\ge 2\).
Our algorithms use exponential space. When the candidate lines are
supplied, they also count the covering subfamilies of every size.
All running times suppress factors polynomial in the input size.

The geometric idea is that among \(n\) distinct points in the plane,
we can find three disjoint groups of \(\lfloor n/6\rfloor\) points each
such that at most one line meets all three. After handling that line
separately, every candidate misses a group. This lets us express the
inclusion--exclusion sum for counting covers as the trace of a product
of three matrices. For rational points, a coloring based on the Fano
plane yields groups of unequal sizes, which we exploit using rectangular
matrix multiplication.

More generally, in a \textsc{Set Cover} instance, a \emph{\(q\)-partite hole}
consists of \(q\) disjoint groups such that every candidate misses at
least one group. For fixed \(q\ge 3\), if each group contains a constant
fraction of the universe, fast evaluation of the hyperclique polynomial
gives a constant saving in the exponent. We combine this result with
Matou\v{s}ek's simplicial partition theorem to count covers of every size
for \(n\) points and a supplied family of semialgebraic regions in
\(2^{(1-\delta)n+o(n)}\) time, where \(\delta>0\) depends only on the
dimension and the description complexity of the regions. This includes
covering points by supplied disks, axis-parallel boxes, and bounded-degree
algebraic hypersurfaces.
\end{abstract}

\begin{center}
\begingroup
\definecolor{holeA}{HTML}{BE664F}
\definecolor{holeB}{HTML}{237F80}
\definecolor{holeC}{HTML}{7761AE}
\definecolor{holeLine}{HTML}{8795A3}
\definecolor{holeInk}{HTML}{283342}
\begin{tikzpicture}[x=1.25cm,y=.8cm,
  line cap=round,line join=round,
  candidate/.style={draw=holeLine,line width=.36pt},
  guide/.style={line width=.38pt,dash pattern=on 1.2pt off 2.5pt}]
  \path[use as bounding box] (-4.45,-2.7) rectangle (4.45,3.98);
  \coordinate (A) at (-2.7,-1.558845727);
  \coordinate (B) at ( 2.7,-1.558845727);
  \coordinate (C) at (0,3.117691454);

  \foreach \p/\col in {A/holeA,B/holeB,C/holeC}{
    \fill[\col!3!white] (\p) ellipse [x radius=.90,y radius=.90];
    \fill[\col!5!white] (\p) ellipse [x radius=.78,y radius=.78];
    \fill[\col!7!white] (\p) ellipse [x radius=.64,y radius=.64];
  }

  \begin{scope}
    \clip (-4.38,-2.65) rectangle (4.38,3.92);
    \foreach \t in {-.20,-.10,0,.10,.20}{
      \draw[candidate]
        (-5,{-1.558845727+\t})--(5,{-1.558845727+\t});
      \draw[candidate]
        (-5,{-5*sqrt(3)+3.117691454+2*\t})--
        ( 5,{ 5*sqrt(3)+3.117691454+2*\t});
      \draw[candidate]
        (-5,{ 5*sqrt(3)+3.117691454+2*\t})--
        ( 5,{-5*sqrt(3)+3.117691454+2*\t});
    }
  \end{scope}

  \foreach \p/\col in {A/holeA,B/holeB,C/holeC}{
    \draw[guide,\col!60!white] (\p) circle (.76);
  }

  \foreach \u in {-.20,-.10,0,.10,.20}{
    \foreach \v in {-.20,-.10,0,.10,.20}{
      \coordinate (pa) at
        ({-2.7+\u/sqrt(3)-2*\v/sqrt(3)},{-1.558845727+\u});
      \coordinate (pb) at
        ({2.7-\u/sqrt(3)+2*\v/sqrt(3)},{-1.558845727+\u});
      \coordinate (pc) at
        ({(\v-\u)/sqrt(3)},{3.117691454+\u+\v});
      \foreach \p/\col in {pa/holeA,pb/holeB,pc/holeC}{
        \fill[white] (\p) circle (1.92pt);
        \filldraw[fill=\col!18!white,draw=\col,line width=.42pt]
          (\p) circle (1.42pt);
      }
    }
  }

  \node[text=holeA,font=\Large,anchor=north east] at (-3.35,-2.12) {$A$};
  \node[text=holeB,font=\Large,anchor=north west] at ( 3.35,-2.12) {$B$};
  \node[text=holeC,font=\Large,anchor=west] at (.88,3.35) {$C$};

  \node[text=holeInk,font=\small] at (0,.14)
    {$\forall\ell\in\mathcal L$};
  \node[text=holeInk,font=\scriptsize,inner sep=0pt] at (0,-.67)
    {$\ell\cap A=\varnothing\ \lor\
       \ell\cap B=\varnothing\ \lor\
       \ell\cap C=\varnothing$};
\end{tikzpicture}
\endgroup

\end{center}

\clearpage
\tableofcontents
\clearpage
\pagenumbering{arabic}
\section{Introduction}\label{sec:intro}
Covering points by lines is a basic problem in computational geometry.
Given $n$ points in the plane, or more generally in $\R^d$, the goal is to cover them with as few lines as possible. This problem, known as \PLC{}, has been studied both in terms of the number $k$ of lines in a solution and in terms of the number $n$ of input points. Langerman and Morin~\cite{langermanmorin} gave a fixed-parameter algorithm parameterized by $k$. In terms of $n$, Afshani, Berglin, van Duijn, and Sindahl Nielsen~\cite{afshani} gave a polynomial-space algorithm running in $\Os(2^n)$ time, where $\Os$ suppresses factors polynomial in the input size. We can also view \PLC{} as a special case of {\sc Set Cover}. For $n\ge 2$, it suffices to consider the lines determined by pairs of input points. Indeed, a line covering only one input point can be replaced by the line through that point and any other input point. The points form the universe, and each candidate line defines the set of points it contains.

For {\sc Set Cover} on a universe of $n$ elements, the standard subset dynamic program runs in $\Os(2^n)$ time~\cite{fkw}. When every candidate set has size at most a fixed constant $b$, Koivisto's partitioning algorithm~\cite{koivisto-bounded} gives a running time of $\Os(2^{(1-\delta_b)n})$ for some $\delta_b>0$. The \emph{Set Cover Hypothesis} of Cygan, Dell, Lokshtanov, Marx, Nederlof, Okamoto, Paturi, Saurabh, and Wahlstr{\"o}m~\cite{cygan-seth} predicts that the dependence on $b$ is necessary. For every $0<\varepsilon<1$, it asserts that there is a constant $b$ for which {\sc Set Cover} with sets of size at most $b$ admits no $\Os(2^{(1-\varepsilon)n})$-time algorithm. In \PLC{}, both the size of a candidate set and the number of candidates containing a given point can grow linearly with $n$. Can we exploit the geometry of the input to improve on the $\Os(2^n)$ running time of Afshani, Berglin, van Duijn, and Sindahl Nielsen?

We answer this question affirmatively. We give deterministic algorithms for \PLC{} running in $\Os(2^{7n/8+o(n)})$ time for real points and $\Os(2^{6n/7+o(n)})$ time for rational points. Both bounds hold in every dimension $d\ge 2$, even when $d$ is part of the input. Our starting point is a geometric observation. Among $n\ge 6$ distinct points in the plane, we can find three disjoint groups of $\lfloor n/6\rfloor$ points each such that at most one line meets all three. Once we handle this exceptional line separately, every remaining candidate misses an entire group.
This structure allows us to use fast matrix multiplication to evaluate the inclusion--exclusion sum for counting covers. More generally, the same principle applies to {\sc Set Cover} whenever the universe contains a fixed number of disjoint groups and each candidate misses at least one of them. Allowing more than three groups lets us address more general geometric {\sc Set Cover} problems.

\subsection{Our results}
For a supplied family of candidates, our algorithms count the covers of every cardinality. Given a universe $P$ and an indexed family $\F=(F_1,\ldots,F_m)$ of subsets of $P$, let $c_k$ be the number of $k$-element subsets $J\subseteq\{1,\ldots,m\}$ for which $\bigcup_{j\in J}F_j=P$. The \emph{cover polynomial} is $C_{P,\F}(z)\coloneqq\sum_{k=0}^m c_k z^k$. If a cover exists, the smallest $k$ with $c_k>0$ is the minimum cover size. We recover a minimum cover of size $k$ with at most $m$ additional calls by testing each candidate in turn and deleting it if $c_k$ remains positive without it. If the polynomial is zero, no cover exists.

All our algorithms are deterministic and may use exponential space. For binary-encoded rational input, $|I|$ denotes the full bit length, and we count bit operations. For arbitrary real input, we count exact arithmetic and sign operations, with $|I|$ measuring the number of input entries and the size of the region descriptions. We write $\omega$ and $\omega(u,v,w)$ for the square and rectangular matrix multiplication exponents over $\mathbb Q$. The latter is the exponent for multiplying an $N^u\times N^v$ matrix by an $N^v\times N^w$ matrix, with dimensions rounded up. \ifdefined\socgshortversion Appendix~A of the full version\else\Cref{app:counts}\fi{} gives the bit bounds for integer entries.

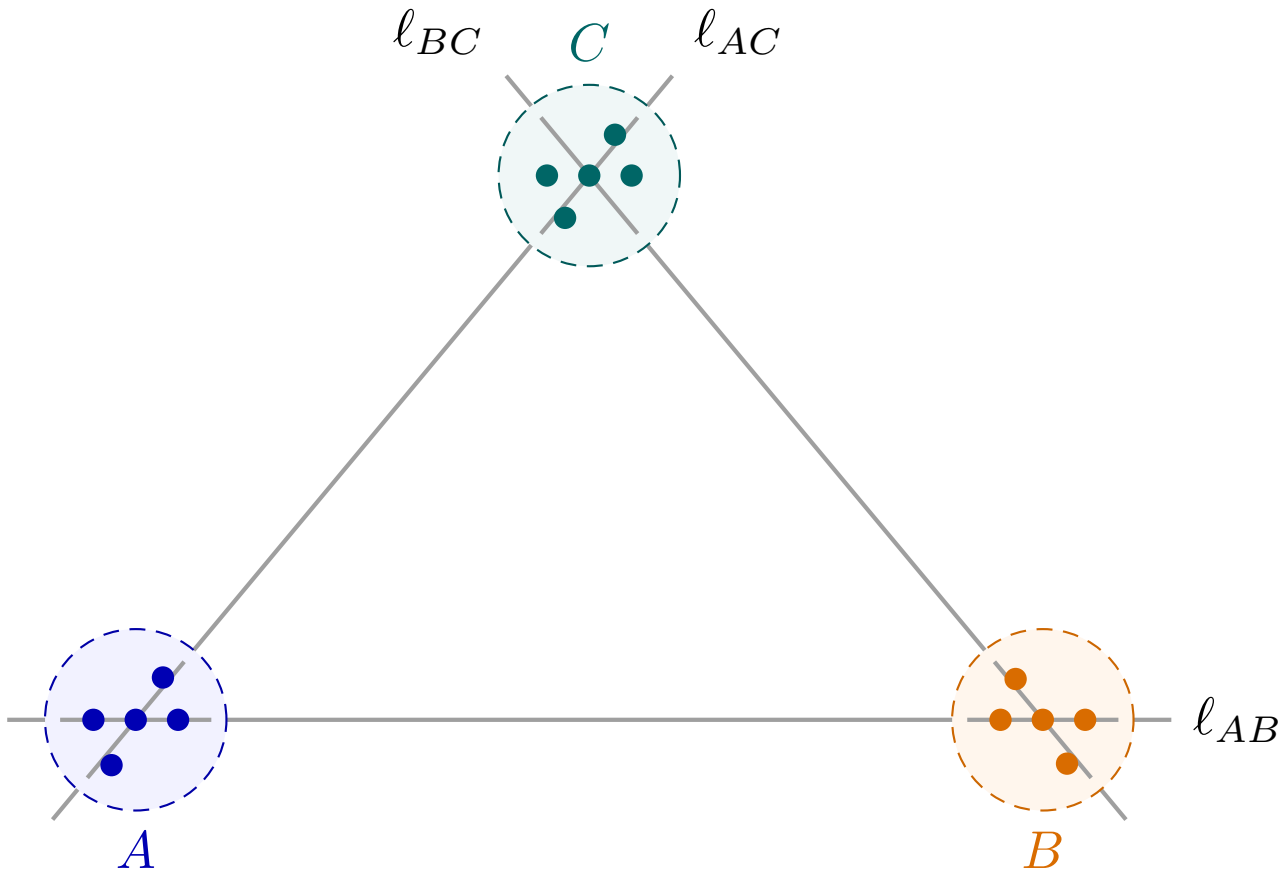
\begin{figure}[t]
\centering
\begin{tikzpicture}[x=1cm,y=1cm,
  every node/.style={font=\small},
  group/.style={circle,draw,densely dashed,minimum size=12mm,inner sep=0pt}]
\draw[gray!75,thick] (-.85,0)--(6.85,0)
  node[right,text=black] {\(\ell_{AB}\)};
\draw[gray!75,thick] (-.55,-.66)--(3.55,4.26)
  node[above right,text=black] {\(\ell_{AC}\)};
\draw[gray!75,thick] (6.55,-.66)--(2.45,4.26)
  node[above left,text=black] {\(\ell_{BC}\)};
\node[group,draw=blue!65!black,fill=blue!5] at (0,0) {};
\node[group,draw=orange!80!black,fill=orange!7] at (6,0) {};
\node[group,draw=teal!70!black,fill=teal!6] at (3,3.6) {};
\draw[gray!75,thick] (-.5,0)--(.5,0) (5.5,0)--(6.5,0);
\draw[gray!75,thick] (-.32,-.384)--(.32,.384)
 (2.68,3.216)--(3.32,3.984);
\draw[gray!75,thick] (5.68,.384)--(6.32,-.384)
 (2.68,3.984)--(3.32,3.216);
\foreach \x/\y in {-.28/0,0/0,.28/0,-.16/-.30,.18/.28}
  \fill[blue!70!black] (\x,\y) circle (2.1pt);
\foreach \x/\y in {5.72/0,6/0,6.28/0,5.82/.27,6.16/-.29}
  \fill[orange!85!black] (\x,\y) circle (2.1pt);
\foreach \x/\y in {2.72/3.6,3/3.6,3.28/3.6,2.84/3.32,3.17/3.87}
  \fill[teal!80!black] (\x,\y) circle (2.1pt);
\node[text=blue!70!black] at (0,-.86) {\(A\)};
\node[text=orange!85!black] at (6,-.86) {\(B\)};
\node[text=teal!80!black] at (3,4.48) {\(C\)};
\end{tikzpicture}
\caption{A three-partite hole for point--line cover. No line contains
one point from each of \(A,B,C\).}
\label{fig:intro-hole}
\end{figure}

\medskip\noindent\textbf{Set cover with a supplied hole.} The property that makes the algorithm for \PLC{} possible can be stated for any set system. Our first result is purely combinatorial and requires no geometric assumptions. It exploits the following structure. \Cref{fig:intro-hole} illustrates it for three point sets.

\begin{definition}[$q$-partite hole]\label{def:qhole}
Let $q\ge 3$ and $t\ge 1$ be integers. A \emph{$q$-partite hole of width $t$}, or \emph{$q$-hole}, in a set system $(U,\F)$ consists of pairwise disjoint blocks $B_1,\ldots,B_q\subseteq U$ of size $t$ each such that every candidate $F_j\in\F$ is disjoint from at least one block.
\end{definition}

The running time depends on algorithms for evaluating the
$q$-hyperclique polynomial.
Informally, consider $q$ disjoint vertex classes, each of size $s$,
and assign an integer weight to every selection of $q-1$ vertices
from distinct classes.
For each choice of one vertex from every class, multiply the
$q$ weights obtained by omitting one chosen vertex at a time,
and sum these products over all choices.
This weighted sum is the $q$-hyperclique polynomial.
See \Cref{def:hyperclique-poly} for its formal definition.
For $q=3$, it is a weighted triangle sum and can be evaluated
using matrix multiplication.

For each fixed $q\ge3$, let $\gamma_q$ be an exponent such that
the $q$-hyperclique polynomial, with $s$ vertices per class and
signed integer weights of at most $L$ bits, can be evaluated
deterministically in $s^{\gamma_q+o(1)}\poly(L)$ bit operations.
We use the following available bounds.
For $q=3$, we may take $\gamma_3=\omega\le9/4$~\cite{openai-matmul,amanov}.
For $q=4$, we may take $\gamma_4=3.957$~\cite[Theorem~2.8]{chanitakuramayu}.
For every fixed $q\ge5$, Fischer's algorithm~\cite[Theorem~2.1]{fischer}
gives an admissible exponent $\gamma_q<q$.
Throughout, put $\kappa_q\coloneqq q-\gamma_q$.

\begin{restatable}{theorem}{qHoleCounting}
\label{thm:introhole}
Fix an integer $q\ge3$.
Let $I=(U,\F)$ be a {\normalfont\sc Set Cover} instance on $n$ elements,
given together with a $q$-hole of width $t$.
Then the cover polynomial $C_{U,\F}(z)$ can be computed in time
$
2^{n-\kappa_qt+o(n)}\poly(|I|).
$
\end{restatable}

For three blocks $A,B,C$, we fix the subset chosen outside the blocks in the inclusion--exclusion formula for the cover polynomial. We assign each candidate to a block it misses. Candidates assigned to $C$ contribute a factor depending only on the subsets chosen in $A$ and $B$, and the other two families give analogous factors. Summing their products over the three subset choices gives a weighted triangle sum. Each block has $2^t$ subsets, so matrix multiplication evaluates the sum in $2^{\omega t+o(t)}\poly(|I|)$ time for each of the $2^{n-3t}$ outside choices. For $q$ blocks, each of the $q$ factors omits one subset choice, giving exactly the $q$-hyperclique polynomial. With \Cref{thm:introhole}, a hole of width linear in $n$ gives a constant saving in the exponent for every fixed $q\ge3$.

Our first geometric application is to \textsc{Point Line Cover},
where the task is to cover a given set of points in $\R^d$ with as few lines
as possible. The input dimension $d$ in \Cref{thm:introplc} affects only the polynomial factor.

\begin{restatable}{theorem}{pointLineCover}
\label{thm:introplc}
Let $I=(P,\F)$ be a \PLC{} instance, where
$P\subseteq\R^d$ consists of $n$ distinct points, $d\ge2$ is part of the
input, and $\F$ is a supplied family of affine lines.
Then the corresponding cover polynomial $C_{P,\F}(z)$ can be computed in time
$2^{(3+\omega)n/6+o(n)}\poly(|I|)$. For rational points, it can also be
computed in time $2^{\rho n+o(n)}\poly(|I|)$,
where~\mbox{$\rho=1-1/3-1/4-1/7+\omega(1/3,1/4,1/7)$}.
\end{restatable}

The bound $\omega\le 9/4$~\cite{openai-matmul,amanov} gives the exponent $7/8$ for real points. The rectangular bounds of Uzna\'nski~\cite{uznanski-matmul} and Amanov, van den Berg, and Zuiddam~\cite{amanov} give $\omega(1/3,1/4,1/7)=7/12$, yielding the exponent $6/7$ for rational points.

In the plane, we show that we can find three disjoint blocks of $t=\lfloor n/6\rfloor$ points each such that at most one exceptional line meets all three. Covers omitting this line can be counted in $2^{n-3t+\omega t+o(n)}\poly(|I|)$ time by the three-block case of \Cref{thm:introhole}. Only covers using the line require a recursive call, and that call removes at least two points. Projection reduces higher-dimensional inputs to the planar case. For rational points, after handling any line containing more than two-thirds of the points, a coloring by the seven points of the Fano plane yields blocks of sizes $\lfloor n/3\rfloor$, $\lfloor n/4\rfloor$, and $\lfloor n/7\rfloor$, after padding and trimming. Their unequal sizes give the rectangular product in \Cref{thm:introplc}.

Our final main result extends the approach to a broad class of
geometric \textsc{Set Cover} instances defined by semialgebraic sets.
A \emph{semialgebraic set} is a subset of $\R^d$ defined by a
finite Boolean combination of polynomial equalities and inequalities.
See Basu, Pollack, and Roy~\cite{bpr} for background.
We say that such a set has \emph{description complexity at most
$(s,b)$} if membership is determined by a supplied Boolean function
of the signs of at most $s$ polynomials of total degree at most $b$
(see \Cref{def:semialgebraic} for a more explicit formulation).
Semialgebraic relations of bounded description complexity are also
studied in discrete geometry, notably in the regularity theory
of Fox, Pach, and Suk~\cite{fps}.

\begin{restatable}{theorem}{geometricCover}
\label{thm:introgeo}
For every fixed choice of integers $d,s,b\ge1$, there exists a
constant $\delta_{d,s,b}>0$ with the following property.
Let $I=(P,\F)$ be a {\normalfont\sc Set Cover} instance with
$P\subseteq\R^d$ and $|P|=n$, where each candidate $F_j\in\F$
is supplied as
$
F_j=P\cap S_j
$
for a semialgebraic set $S_j$ of description complexity at most
$(s,b)$.
Then the cover polynomial $C_{P,\F}(z)$ can be computed in time
$
2^{(1-\delta_{d,s,b})n+o(n)}\poly(|I|).
$
\end{restatable}

We first count covers that use a candidate containing at least $\alpha n$ points, for a constant $\alpha>0$, by fixing the first such candidate in the cover. At most $(1-\alpha)n$ points then remain to be covered. For covers using only smaller candidates, we lift the points so that the defining polynomials become affine forms and apply Matou\v{s}ek's simplicial partition theorem~\cite{matousek}. A candidate contains few whole blocks because each block has a linear number of points. Every block it meets only partially forces a crossing by one of its defining hyperplanes. We choose $\alpha$ and the partition size so that the bounds on whole and partial blocks together leave at least one block missed by each candidate. \Cref{thm:introhole} then counts the remaining covers.

Examples include supplied disks, axis-parallel boxes, and zero sets of bounded-degree polynomials. The saving depends only on the dimension and description complexity. \ifdefined\socgshortversion Section~5 of the full version\else\Cref{sec:extensions}\fi{} also treats freely placed objects and gives algorithms for covering rational points by affine flats of fixed dimension, even when the ambient dimension is part of the input.

\subsection{Related work}\label{subsec:related}

\emph{Exact and parameterized geometric covering.}
Afshani, Berglin, van Duijn, and Sindahl Nielsen~\cite{afshani} gave
\(\Os(2^n)\)-time, polynomial-space algorithms for \textsc{Line Cover}
and \textsc{Curve Cover}.
Our line-cover algorithms improve the exponent in the number of input
points and use exponential space.
Point Line Cover is also fixed-parameter tractable when parameterized
by the target number \(k\) of lines.
Langerman and Morin~\cite{langermanmorin} gave an
\(\Os(k^{2k})\)-time algorithm, followed by improvements due to
Wang, Li, and Chen~\cite{wang-li-chen}.
Afshani, Berglin, van Duijn, and Sindahl Nielsen~\cite{afshani} subsequently obtained a running time of
\(\Os((Ck/\log k)^k)\), where \(C\) is an absolute constant.
The problem also admits a kernel with at most \(k^2\) points.
Kratsch, Philip, and Ray~\cite{kratsch-philip-ray} showed that this
bound is essentially tight: for every \(\varepsilon>0\), a kernel
with \(O(k^{2-\varepsilon})\) points would imply a collapse of the
polynomial hierarchy.
More generally, Langerman and Morin~\cite{langermanmorin} developed
fixed-parameter algorithms for \textsc{Dim-Set-Cover}, parameterized
by the cover size \(k\) and the combinatorial dimension of the set
system.
Their framework includes hyperplane covering and other geometric
covering problems.

\emph{Exact set cover.} The bounded-set-size algorithm follows from Koivisto's partitioning algorithm~\cite{koivisto-bounded} by adding every subset of each candidate to the family. This increases the family size by a factor of at most $2^b$ and preserves the minimum number of sets needed. Nederlof~\cite{nederlof} gives a Monte Carlo algorithm for deciding whether a cover of size at most $k=\sigma n$ exists in $\Os(2^{(1-\Omega(\sigma^4))n})$ time. Cygan, Dell, Lokshtanov, Marx, Nederlof, Okamoto, Paturi, Saurabh, and Wahlstr{\"o}m~\cite{cygan-seth} conjectured that the Strong Exponential Time Hypothesis implies the Set Cover Hypothesis. They did not prove the implication. Belova, Golovnev, Kulikov, Mihajlin, and Sharipov~\cite{belova-barrier} showed that establishing SETH-based exponential lower bounds for {\sc Set Cover} by deterministic fine-grained reductions would imply new circuit lower bounds.

\emph{Approximation and other geometric algorithms.}
Geometry has also been used extensively to obtain approximation
algorithms for \textsc{Set Cover}.
Methods based on \(\varepsilon\)-nets, sampling, and local search
yield improved approximation guarantees for many geometric set
systems~\cite{bronnimann-goodrich,varadarajan-quasiuniform,mustafa-ray}.
For a general introduction to geometric approximation algorithms,
see the book by Har-Peled~\cite{har-peled-book}.

\emph{Partite holes and homogeneous configurations.}
Partite holes are established objects in extremal combinatorics.
If the candidates in \(\F\) are regarded as the hyperedges of a
hypergraph on \(P\), our hole condition says that no hyperedge meets
all \(r\) parts.
The largest possible common size of the parts is the
\emph{\(r\)-partite hole number}.
Bal and DeBiasio~\cite{baldebiasio} study this parameter in connection
with hypergraph expansion and large monochromatic components.
The same condition can be expressed in an \(r\)-uniform hypergraph:
declare an \(r\)-element subset of \(P\) to be an edge whenever it is
contained in some candidate.
A partite hole then has no transversal edge, that is, no edge with
one vertex in each part.

Geometry provides several sources of large configurations of this
kind. The classical result here is  Ceder's six-sector
theorem~\cite[Theorem~3]{ceder}.
More generally, Fox, Pach, and Suk~\cite{fps} study relations on a
fixed number of points in fixed dimension, described by a fixed
number of polynomial sign conditions of bounded degree.
They find large subsets of given point classes such that either
every transversal satisfies the relation or every transversal
avoids it.

\emph{Algebraic ingredients.}
One ingredient of our algorithms is inclusion--exclusion for exact
covering and counting~\cite{bhk}.
The use of matrix multiplication to combine pairwise constraints
appears in clique algorithms~\cite{np} and in Williams' algorithms
for constraint satisfaction~\cite{williams}.
OpenAI~\cite{openai-matmul} reported the square matrix multiplication
bound $\omega\le 9/4$.
Building on that proof, Uzna\'nski~\cite{uznanski-matmul}
and Amanov, van den Berg, and Zuiddam~\cite{amanov} extended the analysis
to rectangular matrix multiplication. In particular, their bounds give
$\omega(u,v,w)=u+v$ for $u\ge v\ge w>0$ whenever $w(u+v)\le uv$.
The faster algorithm for rational points also uses Edmonds'
matroid partition theorem~\cite{edmonds} to construct the blocks;
their unequal sizes are then exploited by rectangular matrix
multiplication.

For more than three parts, the corresponding computation is a
hyperclique polynomial.
Chan, Itakura, Ma, and Yu~\cite{chanitakuramayu} give an explicit
improvement over exhaustive enumeration for the four-part case,
while Fischer~\cite{fischer} gives polynomial evaluation algorithms
for general fixed uniformity.
Alman, Li, Pant, Pratt, and Williams~\cite{almanetal} construct
arithmetic circuits that provide another way to evaluate the
required hyperclique polynomial faster than exhaustive enumeration.

\emph{Geometric partitions and finite candidate families.}
For general regions, our geometric argument uses Matou\v{s}ek's
simplicial partition theorem~\cite{matousek}.
After a polynomial lifting, each polynomial defining a candidate
becomes an affine-linear function.
This allows us to apply the partition theorem's crossing bound to
candidates of bounded description complexity.

For freely placed objects with a fixed number of placement parameters
and fixed description complexity, we use the sign-sampling algorithms
of Basu, Pollack, and Roy~\cite{bpr} to obtain a finite candidate
family realizing all attainable traces on the input.

\Cref{sec:algebra} proves the counting theorem for a supplied hole. \Cref{sec:plc} constructs the blocks for lines and proves both line-cover bounds. \Cref{sec:geo} constructs a hole for semialgebraic regions.
\ifdefined\socgshortversion
\Cref{sec:short-apps} applies the algorithms to budgeted line coverage and to freely placed unit disks. Further applications appear in Section~5 of the full version.
\else
\Cref{sec:extensions} treats freely placed objects, red-blue covering, and covers by flats in affine spaces and rationally represented matroids.
\fi

\section{Covering from a partite hole}\label{sec:algebra}
In this section, we prove \Cref{thm:introhole}, restated below for convenience. 

\qHoleCounting*

\newcommand{\qholeTheoremStatement}{%
Fix $q\ge3$. Given an $n$-element universe $U$, a  family
$\F=(F_1,\ldots,F_m)$ of subsets of $U$, and a $q$-partite hole
of width $t$ for $(U,\F)$, we can compute the cover polynomial $C_{U,\F}(z)$
in $2^{n-(q-\gamma_q)t+o(n)}(n+m)^{\OO(1)}$ time and
exponential space, where $\gamma_q$ is a constant such that the $q$-hyperclique
polynomial (\Cref{def:hyperclique-poly}) can be evaluated
in $s^{\gamma_q+o(1)}\poly(L)$ time on $q$ arrays over $[s]^{q-1}$ with
integer entries of at most $L$ bits.
}

We first present the algorithm for $q=3$, where the main ideas
are easiest to explain, and then extend it to any fixed $q\ge4$.

\subsection{Three-partite holes}\label{subsec:problem}
Let $I=(U,\F)$ be a \textsc{Set Cover} instance on $n$ elements, given
together with a $3$-partite hole of width $t$ with blocks $A,B,C$. Write
$D=U\setminus(A\cup B\cup C)$ and $d=|D|=n-3t$.
Recall that each set in $\F$ is disjoint from at least one of $A,B,C$,
and there is no restriction on how it meets $D$.

To illustrate the idea of the algorithm, we first present an algorithm
for the ideal case $D=\emptyset$, where we seek only the size of a minimum
cover. We then demonstrate how to compute the cover polynomial in the general
case.

\subsubsection{The ideal case}\label{subsec:ideal}
Since $D=\emptyset$, we have $U=A\mathbin{\dot\cup}B\mathbin{\dot\cup}C$.
We compute the minimum cover size in $2^{\omega n/3+o(n)}\poly(|I|)$
time by reducing the problem to finding a minimum-weight triangle, following
the idea of Williams~\cite{williams}.

\begin{figure}[htbp]
\centering
\begin{tikzpicture}[
  x=1.83cm,y=1.27cm,every node/.style={font=\small},
  point/.style={circle,fill=black!80,inner sep=0pt,minimum size=3.5pt},
  block/.style={draw=black!35,rounded corners=3pt},
  set vertex/.style={thick,rounded corners=2pt,inner sep=2pt},
  incidence/.style={line width=.55pt,draw opacity=.80}
]
\colorlet{wideAB}{Blue!66!black}
\colorlet{wideBC}{TealBlue!65!black}
\colorlet{wideCA}{BurntOrange!80!black}

\draw[block,fill=Violet!13] (1.75,1.97) rectangle (2.96,2.73);
\draw[block,fill=OliveGreen!15] (0.26,0.39) rectangle (1.43,1.23);
\draw[block,fill=Goldenrod!18] (3.34,0.39) rectangle (4.51,1.23);
\node[left] at (1.75,2.59) {$A$};
\node[above] at (0.42,1.23) {$B$};
\node[above] at (4.35,1.23) {$C$};

\def\idealElements{a1/1.98/2.51,a2/2.36/2.51,a3/2.74/2.51,
                   a4/1.98/2.18,a5/2.36/2.18,a6/2.74/2.18,
                   b1/0.48/1.02,b2/0.85/1.02,b3/1.22/1.02,
                   b4/0.48/0.60,b5/0.85/0.60,b6/1.22/0.60,
                   c1/3.55/1.02,c2/3.92/1.02,c3/4.29/1.02,
                   c4/3.55/0.60,c5/3.92/0.60,c6/4.29/0.60}
\foreach \v/\px/\py in \idealElements
  \coordinate (\v) at (\px,\py);

\foreach \i/\tint/\px/\py/\members in {
  1/wideAB/0.89/1.91/{a2,a1,b1,b2},
  2/wideAB/1.77/1.53/{a5,a4,b3},
  3/wideBC/2.385/0.19/{b5,c5},
  4/wideBC/2.38/0.88/{b3,b6,c4,c1},
  5/wideCA/3.89/1.91/{a3,c3,c2},
  6/wideCA/2.99/1.53/{a2,a6,c1},
  7/wideAB/2.35/3.31/{a1,a3},
  8/wideAB/-0.25/0.81/{b1,b4},
  9/wideBC/5.02/0.81/{c3,c6}}
{
  \node[set vertex,draw=\tint,text=\tint,fill=\tint!7] (set\i)
    at (\px,\py) {$F_{\i}$};
  \foreach \v in \members
    \draw[incidence,\tint] (set\i) -- (\v);
}

\draw[incidence,wideBC] (set3.south west)
  .. controls (1.60,-0.01) and (0.70,0.21) .. (b4);
\draw[incidence,wideBC] (set3.south east)
  .. controls (3.17,-0.01) and (4.07,0.21) .. (c6);

\foreach \v/\px/\py in \idealElements
  \node[point] at (\v) {};

\foreach \tint/\family/\px in {wideAB/AB/0.88,wideBC/BC/2.38,wideCA/CA/3.88}
{
  \draw[thick,\tint] (\px,-0.19) -- ++(0.25,0)
    node[right,text=\tint] {$\F_{\family}$};
}
\end{tikzpicture}
\caption{The incidence graph joins each candidate set to the elements it
contains. The colors of the candidate vertices and their incident edges
identify the three families. The sets $F_7$, $F_8$, and $F_9$ meet only
$A$, $B$, and $C$, respectively.}
\label{fig:ideal-candidate-sets}
\end{figure}
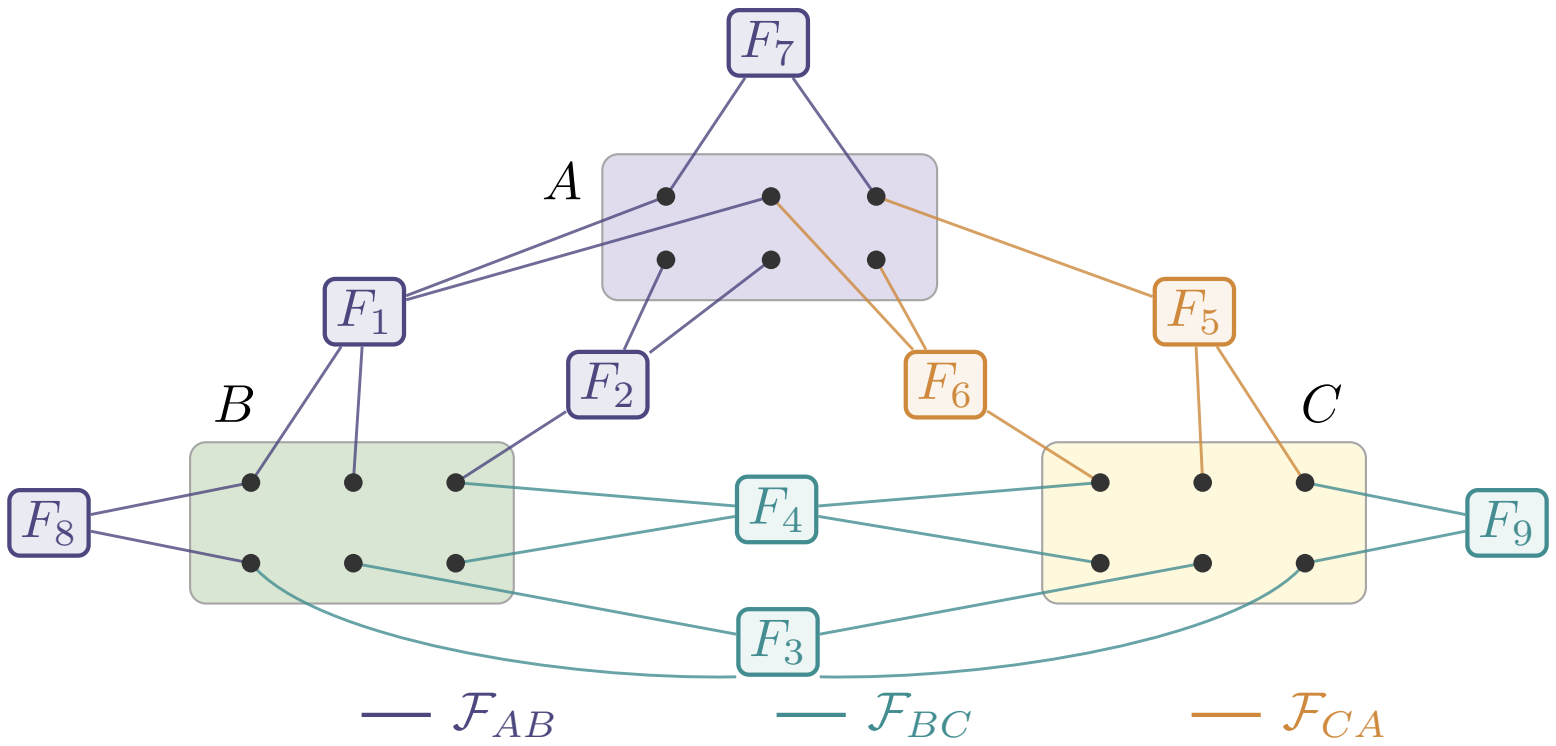

\subparagraph*{Partition the candidate sets.}
We partition the family $\F$ into $\F_{AB}$, $\F_{BC}$, and
$\F_{CA}$, whose members avoid $C$, $A$, and $B$, respectively.
For each indexed candidate set, take the first block in the order
$C,A,B$ that the set avoids and place the set in the corresponding
subfamily. Such a block always exists because every candidate set
avoids at least one of the three blocks.
See \Cref{fig:ideal-candidate-sets} for an illustrative example.

\subparagraph*{Assign responsibility for each element.}
An element in $A$ can only be covered by sets in $\F_{AB}$ or $\F_{CA}$.
Similarly, an element in $B$ can only be covered by sets in $\F_{AB}$ or
$\F_{BC}$, and an element in $C$ only by sets in $\F_{BC}$ or $\F_{CA}$.
For each element, we choose which of its two families is responsible for covering it. We encode these choices by three subsets $X\subseteq A$, $Y\subseteq B$, and $Z\subseteq C$.
In block $A$, we assign $X$ to $\F_{AB}$ and $A\setminus X$ to $\F_{CA}$.
We split $B$ and $C$ analogously.
Thus $\F_{AB}$ is responsible for covering $X\cup(B\setminus Y)$,
$\F_{BC}$ for covering $Y\cup(C\setminus Z)$, and $\F_{CA}$ for
covering $Z\cup(A\setminus X)$. Sets may also cover elements assigned
to other families.

\subparagraph*{Construct the graph.}
For a family $\mathcal G$ and $S\subseteq U$, let $\tau_{\mathcal G}(S)$
be the minimum number of sets from $\mathcal G$ needed to cover $S$, i.e.,
$\tau_{\mathcal G}(S)=
\min\bigl\{|J|:J\subseteq\mathcal G,\; S\subseteq\bigcup_{F\in J}F\bigr\}$,
where the minimum is $+\infty$ if no subfamily of $\mathcal G$ covers $S$.
Standard subset dynamic programming computes $\tau_{\mathcal G}(T)$
for all $T\subseteq S$ in $\Os(2^{|S|})$ time. It starts with
$\tau_{\mathcal G}(\emptyset)=0$ and, for each nonempty $T$, chooses
$p\in T$ and minimizes $1+\tau_{\mathcal G}(T\setminus F)$ over sets
$F\in\mathcal G$ containing $p$.
We write $\tau_{AB}=\tau_{\F_{AB}}$,
and similarly for $\F_{BC}$ and $\F_{CA}$.

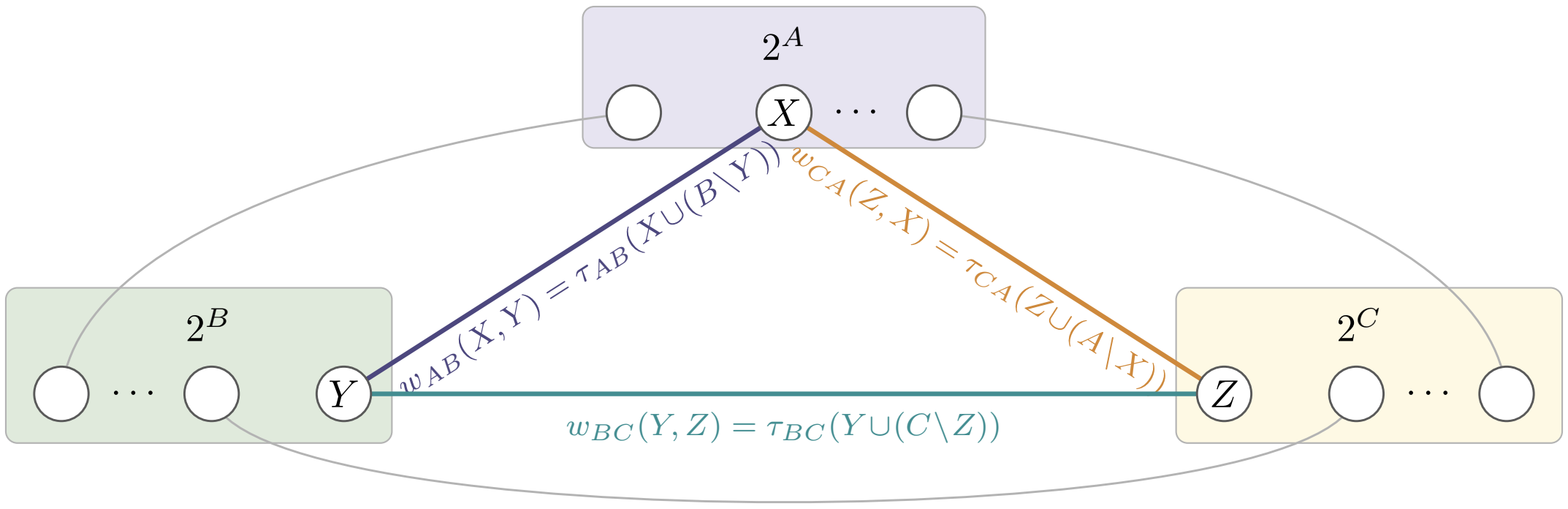
\begin{figure}[htbp]
\centering
\begin{tikzpicture}[
  x=1.36cm,y=1.39cm,every node/.style={font=\small},
  vertex class/.style={rounded corners=3pt,draw=black!30},
  subset vertex/.style={circle,draw=black!65,line width=.55pt,fill=white,
    minimum size=14pt,inner sep=1pt},
  other edge/.style={draw=black!30,line width=.55pt},
  weight/.style={font=\scriptsize,inner sep=1pt}
]
\colorlet{wideAB}{Blue!66!black}
\colorlet{wideBC}{TealBlue!65!black}
\colorlet{wideCA}{BurntOrange!80!black}

\draw[vertex class,fill=Violet!10] (-1.34,1.08) rectangle (1.34,2.00);
\draw[vertex class,fill=OliveGreen!12] (-5.18,-0.84) rectangle (-2.61,0.17);
\draw[vertex class,fill=Goldenrod!14] (2.61,-0.84) rectangle (5.18,0.17);
\node at (0,1.76) {$2^A$};
\node at (-3.83,-0.07) {$2^B$};
\node at (3.83,-0.07) {$2^C$};

\coordinate (aLeft) at (-1.00,1.31);
\coordinate (a) at (0,1.31);
\coordinate (aRight) at (1.00,1.31);
\coordinate (bLeft) at (-4.81,-0.52);
\coordinate (bMiddle) at (-3.81,-0.52);
\coordinate (b) at (-2.93,-0.52);
\coordinate (c) at (2.93,-0.52);
\coordinate (cMiddle) at (3.81,-0.52);
\coordinate (cRight) at (4.81,-0.52);

\draw[other edge] (aLeft)
  .. controls (-2.20,1.18) and (-4.70,0.65) .. (bLeft);
\draw[other edge] (aRight)
  .. controls (2.20,1.18) and (4.70,0.65) .. (cRight);
\draw[other edge] (bMiddle)
  .. controls (-3.65,-1.46) and (3.65,-1.46) .. (cMiddle);
\draw[very thick,wideAB] (b) -- (a)
  node[pos=.525,sloped,below=1.5pt,weight]
    {$w_{AB}(X,Y)=\tau_{AB}(X\!\cup\!(B\!\setminus\!Y))$};
\draw[very thick,wideCA] (a) -- (c)
  node[pos=.475,sloped,below=1.5pt,weight]
    {$w_{CA}(Z,X)=\tau_{CA}(Z\!\cup\!(A\!\setminus\!X))$};
\draw[very thick,wideBC] (b) -- (c)
  node[midway,below=3pt,weight]
    {$w_{BC}(Y,Z)=\tau_{BC}(Y\!\cup\!(C\!\setminus\!Z))$};

\foreach \v in {aLeft,aRight,bLeft,bMiddle,cMiddle,cRight}
  \node[subset vertex] at (\v) {};
\node at (0.50,1.31) {$\cdots$};
\node at (-4.31,-0.52) {$\cdots$};
\node at (4.31,-0.52) {$\cdots$};
\node[subset vertex] at (a) {$X$};
\node[subset vertex] at (b) {$Y$};
\node[subset vertex] at (c) {$Z$};
\end{tikzpicture}
\caption{The three vertex classes consist of subsets of $A$, $B$, and $C$,
respectively. Only a few vertices and edges are shown, with the triangle
on $X,Y,Z$ highlighted.}
\label{fig:triangle}
\end{figure}

Form a tripartite graph whose vertex classes are $2^A,2^B,2^C$.
For $X\subseteq A$ and $Y\subseteq B$, $\F_{AB}$ is responsible
for $X\cup(B\setminus Y)$. Hence the edge between $X$ and $Y$ has weight
$w_{AB}(X,Y)=\tau_{AB}(X\cup(B\setminus Y))$.
Similarly, the other two edges have weights
$w_{BC}(Y,Z)=\tau_{BC}(Y\cup(C\setminus Z))$ and
$w_{CA}(Z,X)=\tau_{CA}(Z\cup(A\setminus X))$.
We omit edges of infinite weight. Running the dynamic program on
$A\cup B$, $B\cup C$, and $C\cup A$ for the respective families gives
all edge weights in $\Os(2^{2t})$ time.
\Cref{fig:triangle} illustrates the construction.

\subparagraph*{Characterize the minimum cover size.}
For a triple $(X,Y,Z)$ of subset states, its triangle weight is
$w(X,Y,Z)=w_{AB}(X,Y)+w_{BC}(Y,Z)+w_{CA}(Z,X)$.

\begin{lemma}\label{lem:triangle-characterization}
If $U=A\mathbin{\dot\cup}B\mathbin{\dot\cup}C$, the minimum cover size is
$\min_{X\subseteq A,\,Y\subseteq B,\,Z\subseteq C}w(X,Y,Z)$,
with value $+\infty$ if no finite-weight triangle exists.
\end{lemma}
\begin{proof}
Fix any finite-weight triangle $(X,Y,Z)$. We construct a cover of size
$w(X,Y,Z)$ by choosing, for each edge, a subfamily that realizes its weight.
The chosen subfamily of $\F_{AB}$ covers
$X\cup(B\setminus Y)$, the one from $\F_{BC}$ covers
$Y\cup(C\setminus Z)$, and the one from $\F_{CA}$ covers
$Z\cup(A\setminus X)$.  Hence their union covers all of $U$.
The three chosen subfamilies are disjoint, so the total number of chosen
candidate sets is exactly $w(X,Y,Z)$. Since the triangle
was arbitrary, the minimum cover size is at most the minimum triangle weight.

Conversely, fix any cover $J$. We construct a triangle of weight
at most $|J|$. For each element, choose one set in $J$ that contains it
and assign the element to the family of that set.
Since $\F_{BC}$ avoids $A$, each element of $A$ is assigned to $\F_{AB}$
or $\F_{CA}$, and similarly for $B$ and $C$.
These assignments determine the states $X,Y,Z$. The candidate sets in
$J\cap\F_{AB}$ cover $X\cup(B\setminus Y)$, so
$\tau_{AB}(X\cup(B\setminus Y))\le |J\cap\F_{AB}|$.
Analogous bounds hold for the other two families. Thus,
$w(X,Y,Z)\le |J\cap\F_{AB}|+|J\cap\F_{BC}|+|J\cap\F_{CA}|=|J|$.
Since $J$ was arbitrary, the minimum triangle weight is at most the
minimum cover size, proving equality.
\end{proof}

\subparagraph*{Compute the minimum triangle weight.}
By \Cref{lem:triangle-characterization}, it suffices to find the minimum
triangle weight in the constructed graph with $N=3\cdot 2^t$ vertices.
This can be done in $N^{\omega+o(1)}\poly(|I|)$ time by using, for
example, the method in~\cite{williams}.
Specifically, we enumerate triples $(i,j,k)$ of edge weights, one for each
pair of vertex classes.
Each edge weight is an integer in $\{0,\ldots,n\}$, since we can cover the
subset assigned to that edge by choosing one set from its family per element.
For each triple, retain only edges of the specified weights and
let $M_{i,j,k}$ be the adjacency matrix of the resulting unweighted graph.
A triangle with these edge weights exists if and only if
$\operatorname{tr}(M_{i,j,k}^3)>0$. The minimum triangle weight is the least $i+j+k$
over triples with positive trace. If no such triple exists, there is no cover.
Constructing the weighted graph takes $\Os(2^{2t})$ time.
For each of the $(n+1)^3$ triples, we form the adjacency matrix and compute
the trace using two matrix multiplications. This takes
$N^{\omega+o(1)}\poly(|I|)$ time per triple.
Since there are polynomially many triples, the same bound holds for
processing all of them. This bound dominates the graph construction time
because $N=3\cdot 2^t$ and $\omega\ge2$.
As the three blocks partition $U$, we have $t=n/3$ and obtain the
following result.

\begin{lemma}
Let $I=(U,\F)$ be a \textsc{Set Cover} instance on $n$ elements, given
together with a $3$-partite hole whose blocks partition $U$. The minimum
cover size can be found, or infeasibility reported, in
$2^{\omega n/3+o(n)}\poly(|I|)$ time.
\end{lemma}

\subsubsection{Inclusion--exclusion for the outside elements}
\label{subsec:outside}
We now consider the general case, where $D$ may be nonempty, and show the
following.

\begin{lemma}\label{thm:threehole}
Let $I=(U,\F)$ be a \textsc{Set Cover} instance on $n$ elements, given
together with a $3$-partite hole of width $t$.
Then the cover polynomial $C_{U,\F}(z)$ can be computed in
$2^{n-3t+\omega t+o(n)}\poly(|I|)=2^{n-(3-\omega)t+o(n)}\poly(|I|)$
time.
\end{lemma}

Write $U=A\mathbin{\dot\cup}B\mathbin{\dot\cup}C\mathbin{\dot\cup}D$ and
$d=|D|$. Two obstacles arise when we try to extend the algorithm for the
ideal case directly.
First, the algorithm must also ensure that the chosen sets cover $D$,
which may be nonempty. One direct extension is to guess, for each
element of $D$, which of the three families must cover it.
Processing these possibilities separately introduces an overhead factor of
$3^d=3^{n-3t}$ in the running-time bound. This overhead is too large for
our purposes.
Second, several assignments can represent the same cover. This does not affect the minimum, but counting triangles would count such a cover more than once, even when
$D=\emptyset$. For example, with $A=\{a\}$, $B=\{b\}$, and $C=\{c\}$, the
cover consisting of $\{a,b\}$ and $\{a,c\}$ gives two triangles because we
can assign $a$ to either $\F_{AB}$ or $\F_{CA}$.

Our algorithm uses the same idea as in the ideal case to partition the
candidate sets into $\F_{AB}$, $\F_{BC}$, and $\F_{CA}$. It then addresses
both obstacles by applying inclusion--exclusion, which sums over subsets
of $D$ to handle the outside elements and counts each cover once.

\begin{lemma}\label{lem:cover-ie}
Let $I=(U,\F)$ be a \textsc{Set Cover} instance with $\F=(F_1,\ldots,F_m)$.
For a subset $T\subseteq U$, let
$E_T=\{j\in[m]:F_j\cap T=\emptyset\}$ be the set of indices of
candidate sets disjoint from $T$. Then
\begin{equation}\label{eq:cover-ie}
 C_{U,\F}(z)=\sum_{T\subseteq U}(-1)^{|T|}(1+z)^{|E_T|}.
\end{equation}
\end{lemma}

\begin{proof}
By the definition of the cover polynomial,
\[
 C_{U,\F}(z)=\sum_{J\subseteq[m],\,\bigcup_{j\in J}F_j=U} z^{|J|}.
\]
For an index set $J\subseteq[m]$, let
$\operatorname{uncov}(J)=U\setminus\bigcup_{j\in J}F_j$ denote the elements
left uncovered by the sets indexed by $J$. The sum
$\sum_{T\subseteq\operatorname{uncov}(J)}(-1)^{|T|}$ is $1$ when
$\operatorname{uncov}(J)=\emptyset$, since only the term for
$T=\emptyset$ is present, and $0$ otherwise by the binomial theorem.
We can therefore rewrite the cover polynomial as
\begin{equation}\label{eq:tri-ie-start}
 C_{U,\F}(z)=\sum_{J\subseteq[m]}z^{|J|}
  \sum_{T\subseteq\operatorname{uncov}(J)}(-1)^{|T|}.
\end{equation}
Interchanging the sums in \cref{eq:tri-ie-start} and
applying the binomial theorem gives
\[
 C_{U,\F}(z)=\sum_{T\subseteq U}(-1)^{|T|}\sum_{J\subseteq E_T}z^{|J|}
 =\sum_{T\subseteq U}(-1)^{|T|}(1+z)^{|E_T|},
\]
since for fixed $T\subseteq U$, the condition
$T\subseteq\operatorname{uncov}(J)$ holds exactly when every set indexed
by $J$ is disjoint from $T$, that is, when $J\subseteq E_T$.
\end{proof}

\begin{proof}[Proof of \Cref{thm:threehole}]
We factor the summand in \cref{eq:cover-ie} using the three blocks and
evaluate the resulting sum by matrix multiplication.

\subparagraph*{Factorization and matrix traces.}
To exploit the $3$-partite hole, write
$T=W\mathbin{\dot\cup}X\mathbin{\dot\cup}Y\mathbin{\dot\cup}Z$ with
$W\subseteq D$, $X\subseteq A$, $Y\subseteq B$, and $Z\subseteq C$.
Let $\F_{AB}$, $\F_{BC}$, and $\F_{CA}$ be the three subfamilies obtained by
partitioning the family $\F$ as in \Cref{subsec:ideal}. Their members
avoid $C$, $A$, and $B$, respectively.
We define
\begin{align*}
 m_{AB}(X,Y;W)
   &=\#\{F_j\in\F_{AB}: F_j\cap(W\cup X\cup Y)=\emptyset\},\\
 m_{BC}(Y,Z;W)
   &=\#\{F_j\in\F_{BC}: F_j\cap(W\cup Y\cup Z)=\emptyset\},\\
 m_{CA}(Z,X;W)
   &=\#\{F_j\in\F_{CA}: F_j\cap(W\cup Z\cup X)=\emptyset\}.
\end{align*}
Every set in $\F_{AB}$ avoids $C$ and hence $Z$. Thus $m_{AB}(X,Y;W)$
counts the sets in $\F_{AB}$ that are disjoint from $T$. A similar
argument applies to $\F_{BC}$ and $\F_{CA}$.
Since the three subfamilies partition $\F$ by index, we have
\[
 |E_T|=m_{AB}(X,Y;W)+m_{BC}(Y,Z;W)+m_{CA}(Z,X;W).
\]
Substituting the decomposition of $T$ and this expression for $|E_T|$
into \cref{eq:cover-ie} gives
\[
 \begin{alignedat}{2}
 C_{U,\F}(z)
 &=\sum_{W\subseteq D}(-1)^{|W|}
   \sum_{X\subseteq A}\sum_{Y\subseteq B}\,
 &&\sum_{Z\subseteq C}(-1)^{|X|}(1+z)^{m_{AB}(X,Y;W)}
   \,(-1)^{|Y|}(1+z)^{m_{BC}(Y,Z;W)}\\
 &&&\hspace{1.7em}\cdot (-1)^{|Z|}(1+z)^{m_{CA}(Z,X;W)}.
 \end{alignedat}
\]

For a fixed $W\subseteq D$ and a numerical value of $z$, define the following
three $2^t\times2^t$ matrices
\begin{align}
 M_{W,z}^{(AB)}[X,Y]&=(-1)^{|X|}(1+z)^{m_{AB}(X,Y;W)},\nonumber\\
 M_{W,z}^{(BC)}[Y,Z]&=(-1)^{|Y|}(1+z)^{m_{BC}(Y,Z;W)},\label{eq:tri-count-matrices}\\
 M_{W,z}^{(CA)}[Z,X]&=(-1)^{|Z|}(1+z)^{m_{CA}(Z,X;W)}.\nonumber
\end{align}
Then it holds that
\begin{equation}\label{eq:tri-master}
 C_{U,\F}(z)=
 \sum_{W\subseteq D}(-1)^{|W|}
      \operatorname{tr}(M_{W,z}^{(AB)}\times M_{W,z}^{(BC)}\times M_{W,z}^{(CA)}).
\end{equation}

\subparagraph*{Computing the coefficients.}
To compute the coefficients, it suffices to evaluate $C_{U,\F}(z)$ at
$z=B_0=2^{m+1}$, where $m=|\F|$.
Each coefficient is a nonnegative integer at most $2^m$, so the
base-$B_0$ digits of this value are exactly the coefficients.

For each $W\subseteq D$, we construct the three matrices in
\cref{eq:tri-count-matrices} with $z=B_0$. Each matrix has $2^{2t}$ entries.
An entry has $O((m+1)^2)$ bits and can be computed in $\poly(|I|)$ time,
for a total time of
$2^{2t}\poly(|I|)$.
Storing the three matrices uses exponential space.
We then compute $\operatorname{tr}(M_{W,B_0}^{(AB)}\times M_{W,B_0}^{(BC)}\times M_{W,B_0}^{(CA)})$ by two square matrix
multiplications on polynomial-bit entries, taking
$2^{\omega t+o(t)}\poly(|I|)$ time. Since $\omega\ge2$, this also
covers matrix construction. Collecting the $2^d$ signed traces as in \cref{eq:tri-master} adds at most $d$ bits to their maximum bit length. We can thus compute the sum's base-$B_0$ digits in polynomial time to obtain the cover polynomial coefficients. The total running time is
$2^{d+\omega t+o(n)}\poly(|I|)
 =2^{n-(3-\omega)t+o(n)}\poly(|I|)$.
\end{proof}

\subsection{From three parts to \texorpdfstring{$q$}{q} parts}\label{subsec:qhole}\label{sec:preliminaries}
We now extend the algorithm for $3$-partite holes to $q$-partite holes
for any fixed $q\ge4$. As in the case $q=3$, we factor each summand
in the inclusion--exclusion formula of \Cref{lem:cover-ie} into
$q$ factors, one for each block of the hole.
To evaluate the resulting sum for $q\ge4$, we need to replace the matrix
trace with the hyperclique polynomial defined as follows.

\begin{definition}[Hyperclique polynomial \cite{fischer}]\label{def:hyperclique-poly}
Let $q\ge3$ and $s\ge1$ be integers.
For a $q$-tuple $x=(x_1,\ldots,x_q)\in[s]^q$, let $x_{-i}$ denote the tuple obtained
by omitting $x_i$. Given integer-valued arrays $A^{(1)},\ldots,A^{(q)}$
of dimensions $\underbrace{s\times\cdots\times s}_{q-1\text{ times}}$,
the \emph{$q$-hyperclique polynomial} is
\[
 \mathcal H_q(A^{(1)},\ldots,A^{(q)})
 =\sum_{x\in[s]^q}\prod_{i=1}^q A^{(i)}[x_{-i}].
\]
In particular, for $q=3$, it is the trace of a product of three matrices.
\end{definition}
It is called the hyperclique polynomial because, given a $(q-1)$-uniform
$q$-partite hypergraph with $s$ vertices per part, it sums the products of
hyperedge weights over all $q$-hypercliques when each entry $A^{(i)}[x_{-i}]$
is set to the integer weight of the hyperedge specified by $x_{-i}$, or to
$0$ if that hyperedge is absent.

\begin{proof}[Proof of \Cref{thm:introhole}]
For every fixed $q\ge3$, we use the same inclusion--exclusion approach.

Let $m=|\F|$ and let $B_1,\ldots,B_q$ be the blocks of the given hole. Write
$R=U\setminus\bigcup_{i=1}^qB_i$ and $r=|R|=n-qt$. Partition the family
$\F$ into $\F_1,\ldots,\F_q$ by assigning each candidate set to the
first block it misses. Recall from \cref{eq:cover-ie} that
$C_{U,\F}(z)=\sum_{T\subseteq U}(-1)^{|T|}(1+z)^{|E_T|}$.
Write each subset $T\subseteq U$ as
$T=W\mathbin{\dot\cup}X_1\mathbin{\dot\cup}\cdots\mathbin{\dot\cup}X_q$
with $W\subseteq R$ and $X_i\subseteq B_i$. Let $X_{-i}$ denote the tuple
of all $X_j$ with $j\ne i$, and define
\[
 m_i(X_{-i};W)
 =\#\{j\in[m]: F_j\in\F_i,\ F_j\cap W=\emptyset,\ 
       F_j\cap X_\ell=\emptyset\ \text{for all }\ell\ne i\}.
\]
Every member of $\F_i$ misses $B_i$, so it avoids $T$ exactly when it
avoids $T\setminus B_i$. Thus $m_i(X_{-i};W)$ counts the indices
in $E_T$ whose sets belong to $\F_i$. The subfamilies partition $\F$ by index, so
$|E_T|=\sum_{i=1}^q m_i(X_{-i};W)$. For a scalar $z$, let $X_{q+1}=X_1$ and define
$M^{(i)}(X_{-i};W,z)=(-1)^{|X_{i+1}|}(1+z)^{m_i(X_{-i};W)}$.
Substituting into the inclusion--exclusion formulation gives
\begin{equation}\label{eq:master}
\begin{aligned}
 C_{U,\F}(z)
 &=\sum_{W\subseteq R}(-1)^{|W|}
 \sum_{X_1\subseteq B_1,\ldots,X_q\subseteq B_q}
 (-1)^{\sum_i|X_i|}(1+z)^{\sum_i m_i(X_{-i};W)}\\
 &=\sum_{W\subseteq R}(-1)^{|W|}
 \sum_{X_1\subseteq B_1,\ldots,X_q\subseteq B_q}
 \prod_{i=1}^q M^{(i)}(X_{-i};W,z).
\end{aligned}
\end{equation}

To compute the cover polynomial, evaluate $C_{U,\F}(z)$ at
$z=B_0=2^{m+1}$. Fix $W\subseteq R$ and let $N=2^t$. For each $j\in[q]$,
fix a bijection between the subsets of $B_j$ and $[N]$.
Under this indexing, the sum over $X_1,\ldots,X_q$ in the second line of
\cref{eq:master} is the
$q$-hyperclique polynomial evaluated on the $q$ arrays
$M^{(i)}(\cdot;W,B_0)$ for $i\in[q]$. Each array is indexed by
$[N]^{q-1}$, and each entry is a signed integer of at most
$L=O((m+1)^2)$ bits.

For each of the $2^r$ subsets of the outside elements, constructing the
$q$ arrays takes $N^{q-1}\poly(|I|)$ time and exponential space,
since there are $qN^{q-1}$ entries, each computable in polynomial time.
Note that $\gamma_q\ge q-1$ since exact evaluation must read all
$qN^{q-1}$ input entries. Thus the assumed evaluation time
$N^{\gamma_q+o(1)}\poly(L)$ also bounds the
construction time up to a polynomial factor in $n+m$.
Since the polynomial has degree at most $m$ and its coefficients lie
in $[0,2^m]$ with $2^m<B_0$, the value $C_{U,\F}(B_0)$ has at most
$m+1$ base-$B_0$ digits, each encoding one coefficient. This value has
$O((m+1)^2)$ bits, so the coefficients can be decoded in polynomial
time. The total running time is
$2^{r+\gamma_qt+o(n)}\poly(|I|)
=2^{n-(q-\gamma_q)t+o(n)}\poly(|I|)$.
\end{proof}

\begin{corollary}\label{cor:34}
Fix $q\ge3$. Let $I=(U,\F)$ be a \textsc{Set Cover} instance on $n$
elements, given together with a $q$-partite hole of width $t$. Then the
cover polynomial $C_{U,\F}(z)$ can be computed in time
\[
\begin{cases}
2^{n-3t/4+o(n)}\poly(|I|) & \text{if } q=3,\\
2^{n-0.043t+o(n)}\poly(|I|) & \text{if } q=4,\\
2^{n-\varepsilon_q t+o(n)}\poly(|I|),\ \text{where } \varepsilon_q>0 \text{ depends only on } q,
  & \text{if } q\ge5.
\end{cases}
\]
\end{corollary}
\begin{proof}
By \Cref{thm:introhole}, the running time is
$2^{n-(q-\gamma_q)t+o(n)}\poly(|I|)$ for any $\gamma_q$ satisfying
the evaluation bound in the theorem. For $q=3$, matrix multiplication
gives $\gamma_3=\omega$, with
$\omega\le9/4$ \cite{amanov}. For $q=4$, we can take
$\gamma_4=3.957$ \cite[Theorem~2.8]{chanitakuramayu}, giving
$q-\gamma_q=0.043$. For each fixed $q\ge5$, the evaluation bound for
$H_{q,q-1}$ in \cite[Theorem~2.1]{fischer} gives $\gamma_q<q$ for
our $q$-hyperclique polynomial. Set $\varepsilon_q=q-\gamma_q$ in this case.
On arrays indexed by $[s]^{q-1}$ with entries in $\{0,1\}$, these
algorithms evaluate the $q$-hyperclique polynomial in
$s^{\gamma_q+o(1)}$ time. Extending the evaluation to signed integer
entries of at most $L$ bits adds only a $\poly(L)$ factor to this
running time (see \Cref{app:counts}).
Substituting them into
\Cref{thm:introhole} gives the stated bounds.
\end{proof}

\section{Point Line Cover}\label{sec:plc}

We prove the two bounds in \Cref{thm:introplc}.

\pointLineCover*

In what follows, we first consider the planar case. We then reduce higher-dimensional instances
to the planar case by projection, obtaining the same running time. Finally,
we give a faster algorithm for rational points by exploiting a $3$-partite hole
with unequal block sizes.

\subsection{Planar Point Line Cover via a 3-partite hole}\label{subsec:planar-plc}

\begin{lemma}\label{lem:planar-plc}
Let $I=(P,\F)$ be a \textsc{Point Line Cover} instance, where
$P\subseteq\R^2$ consists of $n$ distinct points and $\F$ is a supplied
family of affine lines. Then the cover polynomial $C_{P,\F}(z)$ can be
computed in time $2^{(3+\omega)n/6+o(n)}\poly(|I|)$.
\end{lemma}

Using $\omega\le9/4$~\cite{amanov}, \Cref{lem:planar-plc} gives a running time of
$2^{7n/8+o(n)}\poly(|I|)\le 1.8341^n\poly(|I|)$.
The central step is to find a $3$-partite hole of width $\lfloor N/6\rfloor$
in an instance with $N$ distinct planar points. Our algorithm uses a win--win approach, where
we either find such a hole and apply \Cref{thm:threehole}, or reduce the
instance and recurse.

Our algorithm needs the following lemma to bisect two planar point sets.
This lemma is an algorithmic form of a special case of the planar discrete
ham-sandwich theorem
(see, e.g.,~\cite{lomatouseksteiger}). Here, we give a self-contained proof.
\Needspace{5\baselineskip}
\begin{lemma}\label{lem:ham}
Let $L$ and $R$ be finite nonempty planar point sets such that every
point of $L$ lies strictly to the left of every point of $R$. In
polynomial time, a line $h$ through at least one point of each set can
be found such that each of its closed halfplanes contains at least
$\lceil |L|/2\rceil$ points of $L$ and at least $\lceil |R|/2\rceil$
points of $R$.
\end{lemma}
\begin{proof}
Let $a=\lceil |L|/2\rceil$ and
$b=\lceil |R|/2\rceil$. For a slope $s$, let $u_L(s)$ be the $a$-th
smallest intercept $y_p-sx_p$ in $L$, and let $u_R(s)$ be the $b$-th
smallest in $R$. Both $u_L(s)$ and $u_R(s)$ are continuous in $s$. Because every
$R$-point is strictly to the right of every $L$-point, all right
intercepts exceed all left intercepts for sufficiently large negative
$s$, and all are smaller for sufficiently large positive $s$. By the
intermediate value theorem, there is a slope $s_0$ such that
$u_L(s_0)-u_R(s_0)=0$. The line $h$ given by $y=s_0x+u_L(s_0)$
contains a point of each set. The closed halfplane $y-s_0x\le u_L(s_0)$
contains at least $a$ points of $L$, and the closed halfplane
$y-s_0x\ge u_L(s_0)$ contains at least $|L|-a+1\ge a$ points of $L$.
Similarly, each of the two closed halfplanes contains at least $b$
points of $R$. To construct such a line, we enumerate the lines through
pairs in $L\times R$. For each line, we count the points of $L$ and $R$
in each closed halfplane and check the required bounds. This takes
polynomial time.
\end{proof}

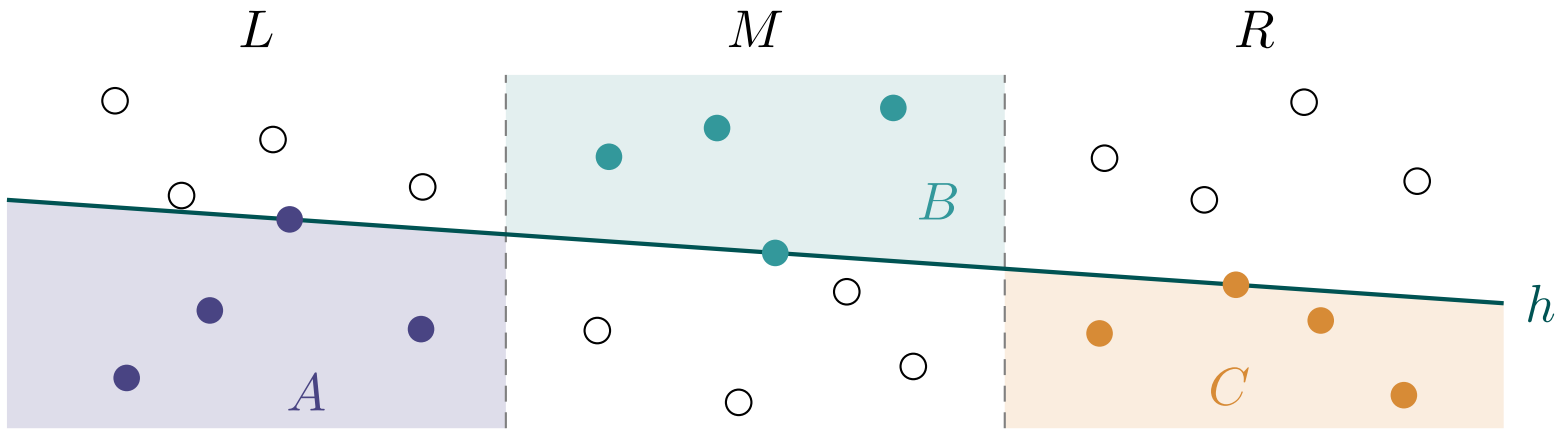
\begin{figure}[!htbp]
\centering
\begin{tikzpicture}[x=1.10cm,y=0.95cm,every node/.style={font=\small}]
\colorlet{blockA}{Blue!72!black}
\colorlet{blockB}{TealBlue!75!black}
\colorlet{blockC}{BurntOrange!85!black}
\def\hSlope{-.08}
\foreach \x/\name in {0/h-left,3/h-lm,6/h-mr,9/h-right}
  \coordinate (\name) at (\x,{\hSlope*(\x-4.5)});
\fill[blockA!12] (0,-1.23)--(3,-1.23)--(h-lm)--(h-left)--cycle;
\fill[blockB!12] (h-lm)--(h-mr)--(6,1.23)--(3,1.23)--cycle;
\fill[blockC!12] (6,-1.23)--(9,-1.23)--(h-right)--(h-mr)--cycle;
\foreach \x in {3,6} \draw[gray,densely dashed] (\x,-1.23)--(\x,1.23);
\draw[teal!65!black,thick] (h-left)--(h-right) node[right] {$h$};
\foreach \x/\y in {.65/1.05,1.6/.78,2.5/.45,1.05/.39,3.55/-.55,4.4/-1.05,5.45/-.8,5.05/-.28,6.6/.65,7.8/1.04,8.48/.49,7.2/.36}
  \draw[fill=white] (\x,\y) circle (2.4pt);
\foreach \x/\y/\tint in {.72/-.88/blockA,2.49/-.54/blockA,1.22/-.41/blockA,
  3.62/.66/blockB,5.33/1/blockB,4.27/.86/blockB,
  6.57/-.57/blockC,8.4/-1/blockC,7.90/-.48/blockC}
  \fill[\tint] (\x,\y) circle (2.5pt);
\foreach \x/\tint in {1.7/blockA,4.62/blockB,7.39/blockC}
  \fill[\tint] (\x,{\hSlope*(\x-4.5)}) circle (2.5pt);
\foreach \x/\lab in {1.5/L,4.5/M,7.5/R} \node at (\x,1.55) {$\lab$};
\foreach \x/\y/\lab/\tint in {1.8/-.98/A/blockA,5.60/.35/B/blockB,7.35/-.94/C/blockC}
  \node[text=\tint] at (\x,\y) {$\lab$};
\end{tikzpicture}
\caption{The construction of $A,B,C$ using the bisecting line $h$.}
\label{fig:separation}
\end{figure}

With \Cref{lem:ham}, we show the following.
\begin{lemma}\label{lem:exception}
Given $N\ge6$ distinct planar points, three disjoint subsets $A,B,C$ of size
$t=\lfloor N/6\rfloor$ each and a geometric line $h$ through at least two
input points can be found in polynomial time such that any line meeting
all three subsets equals $h$.
\end{lemma}
\begin{proof}
We first rotate the coordinate system so that all points have
distinct $x$-coordinates. This can be done in polynomial time.
Sort the points by $x$-coordinate and choose
consecutive groups $L,M,R$, each containing $2t$ points, leaving the
remaining points (at most five) outside these groups. By \Cref{lem:ham},
we can find in polynomial time a common bisector $h$ of the two outer
groups $L$ and $R$ that contains at least one point of each group.

Since $|M|=2t$, one of the two closed halfplanes bounded by $h$ contains
at least $t$ points of $M$. Let $B$ consist of $t$ points of $M$ in that
halfplane. Since $h$ bisects $L$ and $R$, the opposite closed halfplane
contains at least $t$ points of $L$ and at least $t$ points of $R$.
In that halfplane, choose $t$ points of $L$ for $A$ and $t$ points of
$R$ for $C$. See \Cref{fig:separation} for an illustration.

Suppose for contradiction that a line $g\ne h$ contains points
$a\in A$, $b\in B$, and $c\in C$.
Since $L,M,R$ lie in this order from left to right, $b$ lies strictly
between $a$ and $c$ on $g$. Denote the closed halfplane used to choose
$A$ and $C$ by $H_{AC}$ and the opposite closed halfplane by $H_B$.
Since $g\ne h$, the distinct points $a$ and $c$ cannot both lie on $h$.
Both $a$ and $c$ belong to $H_{AC}$, so at least one lies in its interior. By
convexity, every point strictly between $a$ and $c$, including $b$,
then lies in the interior of $H_{AC}$. This contradicts $b\in H_B$.
\end{proof}

{\widowpenalty=10000
Note that \Cref{lem:exception} almost gives a $3$-partite hole of width
$\lfloor N/6\rfloor$. The only possible obstruction is that $h$ belongs
to the candidate family and meets all three blocks. Nevertheless, this
structure is already sufficient for us to derive an algorithm.\par}

\begin{proof}[Proof of \Cref{lem:planar-plc}]
Let $P$ be the input point set and $\F$ the family of candidate
lines. The algorithm computes the cover polynomial $C_{P,\F}(z)$
recursively.
Let $(P',\F')$ denote the residual instance, consisting of the remaining
points and candidate lines. Initially, $(P',\F')=(P,\F)$.
Each call computes $C_{P',\F'}(z)$ using the indexed sets $P'\cap\ell$
for $\ell\in\F'$. If $N=|P'|<6$, compute this polynomial in polynomial
time by inclusion--exclusion (\Cref{lem:cover-ie}). Otherwise, apply
\Cref{lem:exception} to obtain blocks $A,B,C$ of size $\lfloor N/6\rfloor$
each and a geometric line $h$ such that only $h$ can meet all three blocks.

If $h$ does not occur in $\F'$, $A,B,C$ form a $3$-partite hole with
width $\lfloor N/6\rfloor$ for $(P',\F')$. Apply \Cref{thm:threehole}
and return the resulting cover polynomial.

If $h$ occurs in $\F'$, let $J_h$ be the set of indices representing
$h$, and write $\F'\setminus J_h$ for the family obtained by deleting
those indices. Then we have
\begin{equation}\label{eq:plc-recurrence}
 C_{P',\F'}(z)=C_{P',\F'\setminus J_h}(z)
 +\bigl((1+z)^{|J_h|}-1\bigr)C_{P'\setminus h,\F'\setminus J_h}(z).
\end{equation}
To see this, partition the covers of $P'$ according to whether they
use any index in $J_h$. The first term in \cref{eq:plc-recurrence} counts
covers using no index in $J_h$. The second term counts covers using at
least one index in $J_h$. Each cover counted by the second term
decomposes uniquely into a cover of $P'\setminus h$ using indices outside
$J_h$ and a nonempty subset of $J_h$. Conversely, any nonempty subset of
$J_h$ covers $P'\cap h$ and can be added to any cover of $P'\setminus h$
using the other indices to obtain a cover of $P'$.
The two selections are disjoint, so their sizes add, and multiplying
$(1+z)^{|J_h|}-1$ (the generating polynomial for nonempty subsets of
$J_h$) by $C_{P'\setminus h,\F'\setminus J_h}(z)$ gives the
second term in \cref{eq:plc-recurrence}.

The blocks $A,B,C$ form a $3$-partite hole of width $\lfloor N/6\rfloor$
for $(P',\F'\setminus J_h)$, so \Cref{thm:threehole} can be applied to
compute the first term.
For the second term, recurse on $(P'\setminus h,\F'\setminus J_h)$
and multiply by the factor above.
The recursive call retains all indices outside $J_h$, including those
whose lines contain no remaining points. Since $h$ contains at least
two points of $P'$, correctness follows by induction on $N$.
\Cref{fig:plc-exceptional-cases} illustrates the two cases for $h$.

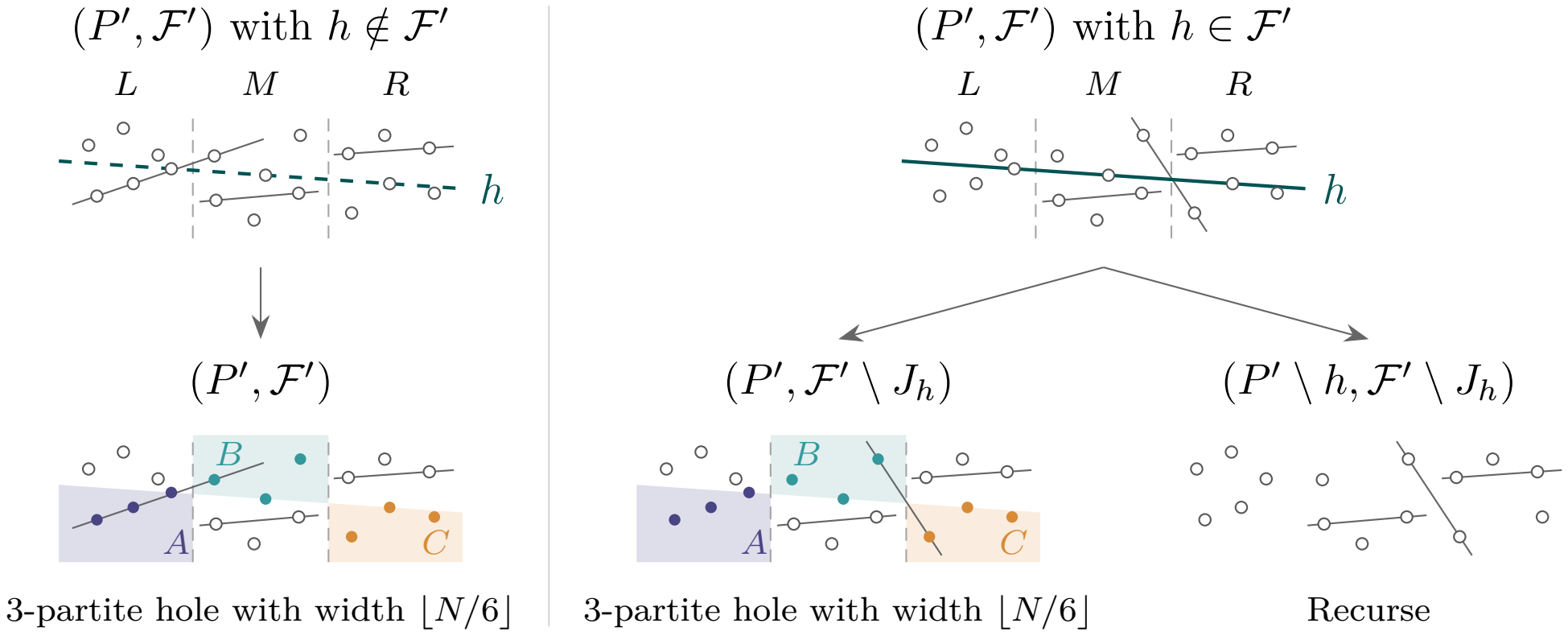
\begin{figure}[htbp]
\centering
\begin{tikzpicture}[
  every node/.style={font=\small},
  ordinary point/.style={circle,draw=black!65,fill=white,inner sep=0pt,minimum size=2.7pt},
  edge/.style={-{Stealth[length=2mm]},draw=black!60},
  panel text/.style={align=center,font=\scriptsize}
]
\colorlet{blockA}{Blue!72!black}
\colorlet{blockB}{TealBlue!75!black}
\colorlet{blockC}{BurntOrange!85!black}
\newcommand{\plcpointpanel}[2]{%
  \def\hSlope{-.08}
  \ifnum#1>0
    \foreach \x/\name in {-1.22/h-left,-.41/h-lm,.41/h-mr,1.22/h-right}
      \coordinate (\name) at (\x,{\hSlope*\x});
  \fi
  \ifnum#1=1
    \fill[blockA!12] (-1.22,-.45)--(-.41,-.45)--(h-lm)--(h-left)--cycle;
    \fill[blockB!12] (h-lm)--(h-mr)--(.41,.45)--(-.41,.45)--cycle;
    \fill[blockC!12] (.41,-.45)--(1.22,-.45)--(h-right)--(h-mr)--cycle;
  \fi
  \ifnum#1>0
    \draw[black!35,densely dashed] (-.41,-.45)--(-.41,.45)
      (.41,-.45)--(.41,.45);
  \fi
  \ifnum#1>1
    \foreach \x/\lab in {-.815/L,0/M,.815/R}
      \node[above,font=\scriptsize] at (\x,.45) {$\lab$};
  \fi
  \draw[black!60] ($(-.27,-.18)!-.2!(.23,-.13)$)
    -- ($(-.27,-.18)!1.24!(.23,-.13)$);
  \draw[black!60] ($(.53,.15)!-.18!(1.02,.19)$)
    -- ($(.53,.15)!1.3!(1.02,.19)$);
  \ifnum#2=0
    \draw[black!60] ($(-.99,-.15)!-.21!(-.28,.134)$)
      -- ($(-.99,-.15)!1.42!(-.28,.134)$);
  \else
    \draw[black!60] ($(.24,.28)!-.23!(.55,-.27)$)
      -- ($(.24,.28)!1.24!(.55,-.27)$);
  \fi
  \ifnum#1=2
    \draw[teal!65!black,dashed,thick] (h-left)--(h-right) node[right] {$h$};
  \fi
  \ifnum#1=3
    \draw[teal!65!black,thick] (h-left)--(h-right) node[right] {$h$};
  \fi
  \foreach \x/\y in {-1.04/.21,-.83/.33,-.62/.14,
    -.27/-.18,-.04/-.32,.23/-.13,.53/.15,.75/.28,1.02/.19}
    \node[ordinary point] at (\x,\y) {};
  \foreach \x/\y/\tint in {-.99/-.15/blockA,-.77/-.062/blockA,
    -.28/.134/blockB,.24/.28/blockB,.55/-.27/blockC,1.05/-.13/blockC} {
    \ifnum#1=1
      \node[circle,fill=\tint,inner sep=0pt,minimum size=2.7pt] at (\x,\y) {};
    \else
      \node[ordinary point] at (\x,\y) {};
    \fi
  }
  \ifnum#1>0
    \foreach \x/\tint in {-.54/blockA,.03/blockB,.78/blockC} {
      \ifnum#1=1
        \node[circle,fill=\tint,inner sep=0pt,minimum size=2.7pt] at (\x,{\hSlope*\x}) {};
      \else
        \node[ordinary point] at (\x,{\hSlope*\x}) {};
      \fi
    }
  \fi
  \ifnum#1=1
    \node[text=blockA,font=\scriptsize] at (-.51,-.31) {$A$};
    \node[text=blockB,font=\scriptsize] at (-.19,.32) {$B$};
    \node[text=blockC,font=\scriptsize] at (1.06,-.31) {$C$};
  \fi
}
\draw[black!18,line width=.35pt] (-2.38,.55)--(-2.38,-4.55);
\node at (-4.75,.36) {$(P',\F')$ with $h\notin\F'$};
\node at (2.18,.36) {$(P',\F')$ with $h\in\F'$};
\begin{scope}[shift={(-4.75,-.84)},xscale=1.36,yscale=1.16]
  \plcpointpanel{2}{0}
\end{scope}
\begin{scope}[shift={(2.18,-.84)},xscale=1.36,yscale=1.16]
  \plcpointpanel{3}{1}
\end{scope}
\draw[edge] (-4.75,-1.60)--(-4.75,-2.19);
\draw[edge] (2.18,-1.60)--(0,-2.19);
\draw[edge] (2.18,-1.60)--(4.36,-2.19);
\node at (-4.75,-2.55) {$(P',\F')$};
\node at (0,-2.55) {$(P',\F'\setminus J_h)$};
\node at (4.36,-2.55) {$(P'\setminus h,\F'\setminus J_h)$};
\begin{scope}[shift={(-4.75,-3.50)},xscale=1.36,yscale=1.16]
  \plcpointpanel{1}{0}
\end{scope}
\begin{scope}[shift={(0,-3.50)},xscale=1.36,yscale=1.16]
  \plcpointpanel{1}{1}
\end{scope}
\begin{scope}[shift={(4.36,-3.50)},xscale=1.36,yscale=1.16]
  \plcpointpanel{0}{1}
\end{scope}
\node[panel text,anchor=base] at (-4.75,-4.50)
  {$3$-partite hole with width $\lfloor N/6\rfloor$};
\node[panel text,anchor=base] at (0,-4.50)
  {$3$-partite hole with width $\lfloor N/6\rfloor$};
\node[panel text,anchor=base] at (4.36,-4.50)
  {Recurse};
\end{tikzpicture}
\caption{Handling the exceptional line $h$ on $N=|P'|$ points.
The bisector $h$ is solid when
available as a candidate and dashed otherwise.}
\label{fig:plc-exceptional-cases}
\end{figure}

Each step applies \Cref{thm:threehole} at most once and makes at most
one recursive call. Each recursive call removes at least two points,
so there are at most $\lfloor n/2\rfloor+1$ applications of
\Cref{thm:threehole} in total.
With $t=\lfloor N/6\rfloor$, we have
$N-3t+\omega t=\frac{3+\omega}{6}N+O(1)$, so each application of
\Cref{thm:threehole} takes $2^{(3+\omega)N/6+o(N)}\poly(|I|)$ time
and uses exponential space.
Constructing the blocks and $h$, forming the residual instances,
handling the base case, and combining the cover polynomials all take
$\poly(|I|)$ time.
Thus the algorithm runs in $2^{(3+\omega)n/6+o(n)}\poly(|I|)$ time
and uses exponential space.
\end{proof}

\subsection{Higher-dimensional Point Line Cover via projection}\label{subsec:projection}
We now turn to \textsc{Point Line Cover} in higher dimensions. Using a
linear projection, we reduce the problem to a planar instance with the
same numbers of points and  candidate lines, obtaining the same
running-time bound as in the planar case.

\begin{lemma}\label{lem:projection}
Given a finite set $P\subseteq\R^d$ with $d\ge2$ and  candidate lines
$\F=(\ell_1,\ldots,\ell_m)$, a linear map $\pi:\R^d\to\R^2$ and planar lines
$\overline{\F}=(\bar\ell_1,\ldots,\bar\ell_m)$ can be constructed in
polynomial time such that
\begin{itemize}[leftmargin=2.1em]
  \item[(i)] $\pi(p)\ne\pi(q)$ for distinct $p,q\in P$,
  \item[(ii)] $p\in\ell_j \Longleftrightarrow \pi(p)\in\bar\ell_j$
    for every $p\in P$ and $j\in[m]$.
\end{itemize}
\end{lemma}
\begin{proof}
We first construct the required projection explicitly.  For a point
$p=(p_1,\ldots,p_d)\in\R^d$ and a scalar $s$, define the linear map
\begin{equation}\label{eq:moment-projection}
\pi_s(p)=\left(\sum_{i=1}^d p_i s^{i-1},\ 
                    \sum_{i=1}^d p_i s^{d(i-1)}\right)\in\R^2.
\end{equation}
We next show that a value of $s$ can be found in polynomial time such that
$\pi_s$ is injective on $P$ and three distinct points in $P$ are collinear
if and only if their images under $\pi_s$ are collinear.
To do so, we bound the number of values that violate either condition
and test enough consecutive integers to find a valid value.

First take two distinct points $p,q\in P$, write $u=q-p$, and denote
the difference between the first coordinates of $\pi_s(q)$ and $\pi_s(p)$
by $a_u(s)=\sum_{i=1}^{d}u_i s^{i-1}$. Since $u\ne 0$, this nonzero
polynomial has degree at most $d-1$. The projections of $p$ and $q$ coincide
only if $a_u(s)=0$, which happens for at most $d-1$ values of $s$.

Next take a noncollinear triple $p,q,r\in P$, write $u=q-p$ and $v=r-p$,
and define
\[
  b_{u,v}(s)=a_u(s)a_v(s^d)-a_v(s)a_u(s^d)
  =\sum_{i=1}^d\sum_{j=1}^d
      (u_i v_j-v_i u_j)s^{\,(i-1)+d(j-1)}.
\]
Note that $\pi_s(u)=(a_u(s),a_u(s^d))$ and $\pi_s(v)=(a_v(s),a_v(s^d))$,
so the projected triple is collinear if and only if $b_{u,v}(s)=0$.
Distinct ordered pairs $(i,j)$ give distinct exponents $(i-1)+d(j-1)$.
Since $u$ and $v$ are linearly independent, at least one coefficient
$u_i v_j-v_i u_j$ is nonzero. Thus $b_{u,v}$ is a nonzero polynomial of
degree at most $d^2-1$. Consequently, for each originally noncollinear triple,
at most $d^2-1$ values of $s$ make its projections collinear. Every
originally collinear triple remains collinear under any linear map.

With $n=|P|$, the two bounds above exclude at most
$B=(d-1)\binom n2+(d^2-1)\binom n3$ values of $s$ in total.
Thus, testing $s=0,1,\ldots,B$ in order finds a valid value in polynomial time.
Let $s^*$ be the value found and write $\pi=\pi_{s^*}$.

We now turn to the lines.
For each candidate line $\ell$, we construct a planar line $\bar\ell$ with the same
trace $T_\ell=P\cap\ell$ under the correspondence $p\mapsto\pi(p)$.

\begin{enumerate}[leftmargin=2.1em]
\item If $|T_\ell|\ge2$, choose two distinct points $p,q\in T_\ell$
  and let $\bar\ell$ be the line through $\pi(p)$ and $\pi(q)$.
  For any other $r\in P$, we have $r\in\ell$ if and only if $p,q,r$ are
  collinear, and by the choice of $\pi$ this holds if and only if $\pi(r)\in\bar\ell$.
  Hence $\bar\ell\cap\pi(P)=\pi(T_\ell)$.
\item If $T_\ell=\{p\}$, choose a line through $\pi(p)$ avoiding all other projected points.
  One of the slopes $0,\ldots,n-1$ works, since each of the other $n-1$ points forbids at most one slope.
\item If $T_\ell=\varnothing$, choose a line avoiding $\pi(P)$, e.g.,
  the vertical line $x=1+\max(\{0\}\cup\{a:(a,b)\in\pi(P)\})$.
\end{enumerate}

For each candidate line $\ell$, we compute $T_\ell=P\cap\ell$ and construct
$\bar\ell$ in polynomial time. For rational input, \Cref{eq:moment-projection}
and $s^*\le B$ bound the bit lengths of the projected coordinates and planar
line coefficients by a polynomial in the input size.
\end{proof}

\Cref{lem:projection} reduces an instance in $\R^d$ to an instance in $\R^2$
that preserves the number of points and the point-line incidences
for each candidate index. Thus the two instances have the same cover
polynomial. With \Cref{lem:planar-plc}, we have the following.

\begin{lemma}\label{thm:hdlines}
Let $I=(P,\F)$ be a \textsc{Point Line Cover} instance, where
$P\subseteq\R^d$ consists of $n$ distinct points with $d\ge2$ and $\F$ is
a supplied family of affine lines. Then the cover polynomial $C_{P,\F}(z)$
can be computed in time $2^{(3+\omega)n/6+o(n)}\poly(|I|)$.
\end{lemma}

Using $\omega\le9/4$~\cite{amanov}, \Cref{thm:hdlines} gives
$2^{7n/8+o(n)}\poly(|I|)\le 1.8341^n\poly(|I|)$ time.

\subsection{A faster algorithm for rational points}\label{subsec:fano}
We now give a faster algorithm for rational points. The main idea is to
construct a 3-partite hole with unequal block sizes. To exploit such a hole, we
need a version of \Cref{thm:threehole} that allows unequal blocks.
The factorization of the inclusion--exclusion
summands in the proof of \Cref{thm:threehole} still applies. The matrices in
the resulting trace formula (\Cref{eq:tri-master}) would be rectangular, so
we replace square matrix multiplication with fast rectangular matrix multiplication.
For fixed $u,v,w>0$, we denote by $\omega(u,v,w)$ the \emph{rectangular matrix
multiplication exponent} over $\mathbb Q$, defined as the least real number $\tau$ for which
an $\lceil N^u\rceil\times\lceil N^v\rceil$ matrix can be multiplied by
an $\lceil N^v\rceil\times\lceil N^w\rceil$ matrix using
$N^{\tau+o(1)}$ arithmetic operations.
We first obtain the following lemma.

\begin{lemma}\label{lem:unequal-threehole}
Fix rationals $a\ge b\ge c>0$. Let $I=(U,\F)$ be a \textsc{Set Cover}
instance on $n$ elements, given together with
disjoint blocks $A,B,C\subseteq U$ of sizes $\lfloor an\rfloor$,
$\lfloor bn\rfloor$, and $\lfloor cn\rfloor$, respectively, such that each
set in $\F$ misses at least one of the three blocks. Then the cover
polynomial $C_{U,\F}(z)$ can be computed in
$2^{(1-a-b-c+\omega(a,b,c))n+o(n)}\poly(|I|)$ time.
\end{lemma}
\begin{proof}
Let $D=U\setminus(A\cup B\cup C)$ and $m=|\F|$.
Recall from \Cref{eq:tri-master} that the cover
polynomial is the sum of $(-1)^{|W|}\operatorname{tr}(M_{W,z}^{(AB)}\times
M_{W,z}^{(BC)}\times M_{W,z}^{(CA)})$ over $W\subseteq D$.
The matrices $M_{W,z}^{(AB)}$, $M_{W,z}^{(BC)}$, and $M_{W,z}^{(CA)}$ have
dimensions $2^{|A|}\times2^{|B|}$, $2^{|B|}\times2^{|C|}$, and $2^{|C|}\times2^{|A|}$,
respectively (see the proof of \Cref{thm:threehole} for their definitions).
The correctness of \Cref{eq:tri-master} is independent of the sizes of
$A,B,C$, so the formula also holds here.
As in the proof of \Cref{thm:threehole}, we compute the trace for each
$W\subseteq D$ with $z=B_0=2^{m+1}$, so the matrix entries are integers of
polynomial bit length. We first compute
$M_{W,z}^{(AB)}M_{W,z}^{(BC)}$ in $2^{\omega(a,b,c)n+o(n)}\poly(|I|)$ time.
We then take the entrywise inner product with the
transpose of $M_{W,z}^{(CA)}$ in
$2^{(a+c)n}\poly(|I|)$ time. Building the matrices takes
$2^{(a+b)n}\poly(|I|)$ time. Since $c\le b$ and $\omega(a,b,c)\ge a+b$,
computing the trace for each $W$ takes $2^{\omega(a,b,c)n+o(n)}\poly(|I|)$ time.
Summing the signed traces over the $2^{n-|A|-|B|-|C|}$ subsets of $D$
and decoding the base-$B_0$ digits gives the cover polynomial in
$2^{(1-a-b-c+\omega(a,b,c))n+o(n)}\poly(|I|)$ time and exponential space.
\end{proof}

We distinguish two cases in our algorithm.
If many input points are collinear,
we exploit this collinearity to solve the instance quickly. Otherwise,
we construct a $3$-partite hole with possibly unequal block sizes and
apply \Cref{lem:unequal-threehole} to solve the instance.

The following lemma gives the algorithm for the first case.

\begin{lemma}\label{lem:linecore}
Let $I=(P,\F)$ be a \textsc{Point Line Cover} instance, where $P$ consists
of $n$ distinct planar points and $\F$ is a family of candidate lines.
If $P$ contains $k$ collinear points, the cover polynomial $C_{P,\F}(z)$
can be computed in $2^{n-k}\poly(|I|)$ time.
\end{lemma}
\begin{proof}
We first find in polynomial time a line $h$ containing at least $k$
points of $P$. Let $H=P\cap h$ be the points on $h$ and
$D=P\setminus H$ the remaining points.

We apply inclusion--exclusion over $D$, rewriting the formula in
\Cref{lem:cover-ie}. For $T\subseteq P$, let $E_T$ be the set of indices
of candidate lines that avoid $T$. Splitting $T$ into $W=T\cap D$ and
$X=T\cap H$ gives
\[
 C_{P,\F}(z)=\sum_{T\subseteq P}(-1)^{|T|}(1+z)^{|E_T|}
 =\sum_{W\subseteq D}(-1)^{|W|}
   \underbrace{\sum_{X\subseteq H}(-1)^{|X|}(1+z)^{|E_{W\cup X}|}}_{G_W(z)}.
\]
For a fixed $W$, retain only candidates that avoid $W$. By
\Cref{lem:cover-ie} again, $G_W(z)$ is the cover polynomial on $H$ for these
candidates. To compute $G_W(z)$, let $m_h$ be the number of retained
indices representing $h$ and $m_{\ne h}$ the number representing lines
distinct from $h$. Among the
latter indices, let $m_{\emptyset}$ count those whose lines avoid $H$.
For each $p\in H$, let $m_p$ count those whose lines meet $H$ only at
$p$. Since a line distinct from $h$ meets $H$ in at most one point, we
have $m_{\ne h}=m_{\emptyset}+\sum_{p\in H}m_p$. It holds that
\[
 G_W(z)=\bigl((1+z)^{m_h}-1\bigr)(1+z)^{m_{\ne h}}
       +(1+z)^{m_{\emptyset}}\prod_{p\in H}\bigl((1+z)^{m_p}-1\bigr).
\]
To see this, partition the covers of $H$ according to whether they use
an index representing $h$. The first term counts covers that select a
nonempty subset of the $m_h$ indices representing $h$. This subset
covers all of $H$, so any subset of the other $m_{\ne h}$ indices can
be added. The second term counts covers using only lines distinct from
$h$, with at least one index from each group of size $m_p$ and any
subset of the $m_{\emptyset}$ indices that avoid $H$.
In particular, when $h$ lies outside the candidate family, $m_h=0$ and
the first term vanishes.

As in the proof of \Cref{thm:threehole}, we evaluate the outer sum at
$z=2^{|\F|+1}$ and decode the coefficients. Each of the at most
$2^{n-k}$ terms can be computed and added to the running sum in
polynomial time.
\end{proof}

We now consider the case where no line contains too many input points.
To apply \Cref{lem:unequal-threehole}, we seek a $3$-partite hole whose
block-size proportions $a\ge b\ge c$ give a good saving
$a+b+c-\omega(a,b,c)$ in the running-time exponent. Roughly speaking, we want
both the total block size $a+b+c$ and the smallest block size $c$ to be large.
The latter matters because $\omega(a,b,c)\ge a+b$ implies that the saving is
at most $c$.

The main idea is to color the input points and group the color classes
into three blocks so that no line meets all three. To this end, we use
the seven nonzero vectors of $\mathbb F_2^3$ as colors. These vectors are
the points of the Fano plane, whose lines (called Fano lines) are the
triples $\{u,v,u+v\}$ for distinct nonzero vectors $u$ and $v$.
We then use the Fano lines to group the color classes and obtain a
$3$-partite hole. To obtain blocks of the desired sizes, we need to
bound the number of points of each color and the total number of
points whose colors lie on each Fano line. We first give a coloring
with the required properties and then construct the blocks from its color classes.

\begin{lemma}\label{lem:fanobalance}
Let $q$ be a positive integer and let $P$ be a set of $3q$ distinct
rational planar points such that no $2q+1$ of them are collinear.
A coloring $\chi:P\to\mathbb F_2^3\setminus\{0\}$ with the following
properties can be computed in polynomial time.
\begin{enumerate}[leftmargin=2.1em]
  \item[(i)] The colors of any three collinear points in $P$ lie on
    a single Fano line.
  \item[(ii)] For any Fano point $c$,
    at most $q$ points $p\in P$ satisfy $\chi(p)=c$.
  \item[(iii)] For any Fano line $L$,
    at most $2q$ points $p\in P$ satisfy $\chi(p)\in L$.
\end{enumerate}
\end{lemma}
\begin{proof}
Our approach is to start with a coloring that satisfies (i) and repeatedly update it, preserving (i) at each step, until (ii) and (iii) also hold.

\subparagraph*{Initial coloring.}
For each $p=(x,y)\in P$, let $\hat p$ be the primitive integer vector
proportional to $(x,y,1)^{\mathsf T}$ with positive last coordinate.
Here primitive means that the coordinates have greatest common divisor one.
Give $p$ the initial color $\hat p\bmod 2$, i.e., the coordinatewise
reduction of $\hat p$ modulo two. The color is feasible (i.e., nonzero)
by primitivity.

To show that the initial coloring satisfies (i), consider any three
collinear points in $P$. The matrix with their primitive integer vectors
as columns has determinant zero. Reducing this matrix
modulo two preserves the zero determinant. The three columns of the
reduced matrix are the colors of the three points, so these colors span
a subspace of dimension at most two. They therefore lie among the nonzero
vectors of a two-dimensional subspace of $\mathbb F_2^3$, which form a
Fano line.

\subparagraph*{Update rule.}
The unique nonzero vector of a one-dimensional subspace of $\mathbb F_2^3$
is a Fano point, and the three nonzero vectors of a two-dimensional
subspace form a Fano line.
Thus (ii) and (iii) are equivalent to requiring at most
$jq$ points with colors in each $j$-dimensional subspace, for
$j\in\{1,2\}$. If a $j$-dimensional subspace $U$ contains the colors of $h>jq$ points,
we update the integer vectors as follows and then reduce them modulo two
to obtain the new colors. Choose a unimodular integer matrix $W$ whose reduction modulo
two maps $U$ to the span of the first $j$ coordinate vectors.
To obtain $W$, perform row reduction over $\mathbb F_2$ and lift the
row swaps and additions to integer operations. In dimension three this
takes a constant number of operations, so the entries of $W$ are bounded
by an absolute constant.

Apply $W$ to every vector, double its first $j$ coordinates, and divide
each resulting all-even vector by two. Exactly the $h$ vectors whose
colors were in $U$ are divided. After applying $W$, each of these
vectors has an odd entry among its first $j$ coordinates and even
entries elsewhere. Every other vector has an odd entry outside its
first $j$ coordinates. Thus every vector has an odd entry after the
update. No odd prime can divide all entries of an updated vector,
because both $W$ and the doubling are invertible modulo every odd
prime. The vectors therefore remain primitive. For any three collinear input points, the determinant of their three
columns starts at zero. Each update multiplies that determinant by
the determinant of the common matrix for applying $W$ and doubling,
and by $1/2$ for each of the three columns that is divided. Thus the
determinant stays zero, and reducing the updated columns modulo two
gives colors on a single Fano line by the initial-coloring argument.

\subparagraph*{Number of updates.}
We use a partition $\mathcal T$ of
the input vectors into $q$ independent triples. By Edmonds' matroid
partition theorem~\cite{edmonds}, a partition into $q$ independent
parts exists if $|S|\le q\operatorname{rank}(S)$ for every subset $S$.
A rank-one subset contains at most one vector because proportional
input vectors would give the same point after scaling the last coordinate
to one. For a rank-two subset, the vectors satisfy a common nonzero
linear equation $aX+bY+cZ=0$, so the corresponding input points lie
on the line $ax+by+c=0$. This gives at most $2q$ vectors by the
collinearity assumption. A rank-three subset contains at most $3q$ vectors. The empty subset also satisfies the condition.
As the $3q$ vectors are partitioned into $q$ independent parts of
size at most three, each part is a triple. We use $\mathcal T$ only
in the analysis.

For each triple in $\mathcal T$, consider the matrix whose columns
are its current vectors. Let $\Phi$ be the sum of the exponents of two in the
absolute values of these determinants. They remain nonzero integers throughout,
so $\Phi\ge0$. In an update, the common transformation multiplies
each absolute determinant by $2^j$, and each of the $h$ divisions
contributes a factor $1/2$ to exactly one triple. Hence $\Phi$
decreases by $h-jq\ge1$. If the initial primitive coordinates have
at most $L$ bits, each initial determinant has at most $3L+O(1)$
bits. There are therefore $O(q(L+1))$ updates, and each increases
coordinate bit lengths by at most a constant. The initial primitive
vectors and each update take polynomial time to compute. At termination,
all subspaces satisfy the bounds. We define $\chi(p)$ to be the final
color of each $p\in P$.
\end{proof}

\Needspace{7\baselineskip}
With \Cref{lem:fanobalance}, we can construct three blocks as follows.

\begin{lemma}\label{lem:fanohole}
Let $q$ be a positive integer and let $P$ be a set of $N=3q$ distinct
rational planar points such that no $2q+1$ of them are collinear.
In polynomial time, three disjoint subsets of $P$ of sizes
$\lfloor N/3\rfloor$, $\lfloor N/4\rfloor$, and $\lfloor N/7\rfloor$
can be found such that every geometric line misses at least one of them.
\end{lemma}
\begin{proof}
Apply \Cref{lem:fanobalance} to obtain a coloring $\chi$ of $P$.

Let $A$ be a heaviest color class, with color
$p\in\mathbb F_2^3\setminus\{0\}$. For each other color
$u\in\mathbb F_2^3\setminus\{0,p\}$, the Fano line through $p$ and $u$
is $\{p,u,u+p\}$. Thus the three Fano lines through $p$ partition the six
other colors into three pairs $\{u,u+p\}$. The weight of a pair is the
number of input points with either of its colors. Let $B$ consist of the
points with colors in the heaviest pair and $C$ of those with colors in
the other two pairs. See \Cref{fig:fanopairs}. A Fano line avoiding $p$ misses the color of $A$.
A Fano line through $p$ contains exactly one of the three pairs,
so it misses the colors of $B$ or $C$.
Thus no Fano line meets all three color groups.

We show that every geometric line misses at least one of $A,B,C$.
Suppose for contradiction that a geometric line meets all three blocks.
Choose one point from each block on that line. The three points are
collinear, so by \Cref{lem:fanobalance}(i), their colors lie on a single Fano line. This line meets
all three color groups, contradicting the choice of the groups.

\begin{figure}[htbp]
\centering
\begin{tikzpicture}[x=1.01036cm,y=1.25cm,every node/.style={font=\small},
 col/.style={circle,inner sep=2.2pt,draw=white,line width=.4pt},
 highlight/.style={fill opacity=.72}]
\coordinate (P) at (0,2.8); \coordinate (Q) at (-2,0); \coordinate (R) at (2,0);
\coordinate (U) at (-1,1.4); \coordinate (V) at (1,1.4);
\coordinate (W) at (0,0); \coordinate (O) at (0,{2.8/3});
\path[highlight,fill=teal!27] plot[smooth cycle,tension=.85] coordinates
  {(-.29,2.81) (-.13,3.05) (.16,3.03) (.30,2.80) (.13,2.57) (-.17,2.57)};
\path[highlight,fill=blue!22] plot[smooth cycle,tension=.85] coordinates
  {(-2.30,.02) (-2.02,.54) (-1.55,1.14) (-1.14,1.61) (-.88,1.65)
   (-.71,1.43) (-.91,1.10) (-1.36,.61) (-1.73,-.04) (-2.02,-.23)};
\path[highlight,fill=orange!32] plot[smooth cycle,tension=.85] coordinates
  {(-.25,.97) (.10,1.20) (.54,1.37) (.98,1.65) (1.28,1.56)
   (1.75,.83) (2.26,.13) (2.22,-.19) (1.54,-.28) (.63,-.25)
   (-.18,-.19) (-.28,.18)};
\draw[gray] (Q)--(R) (Q)--(V) (R)--(U);
\draw[gray] (O) circle [radius={3.5cm/3}];
\draw[purple!75!black,line width=1pt] (Q)--(P)--(R) (P)--(W);
\node[col,fill=black!90,label=above:{$p$}] at (P) {};
\node[col,fill=blue!70!black,label=left:{$u$}] at (Q) {};
\node[col,fill=violet!72!black,label=above left:{$p+u$}] at (U) {};
\node[col,fill=red!80!black,label=right:{$v$}] at (R) {};
\node[col,fill=magenta!75!black,label=above right:{$p+v$}] at (V) {};
\node[col,fill=olive!80!black,label=below:{$u+v$}] at (W) {};
\node[col,fill=orange!88!black] at (O) {};
\node[anchor=west,font=\scriptsize,inner sep=0pt] at (.22,{2.8/3}) {$p{+}u{+}v$};
\end{tikzpicture}
\caption{The Fano plane on the seven nonzero vectors of $\mathbb F_2^3$.
Its seven lines are drawn as six straight segments and one circle.
Here $p,u,v$ form a basis. The three highlighted lines through $p$ define the
three pairs. The highlighted regions mark $A$ (top), $B$ (left), and $C$ (right).}
\label{fig:fanopairs}
\end{figure}
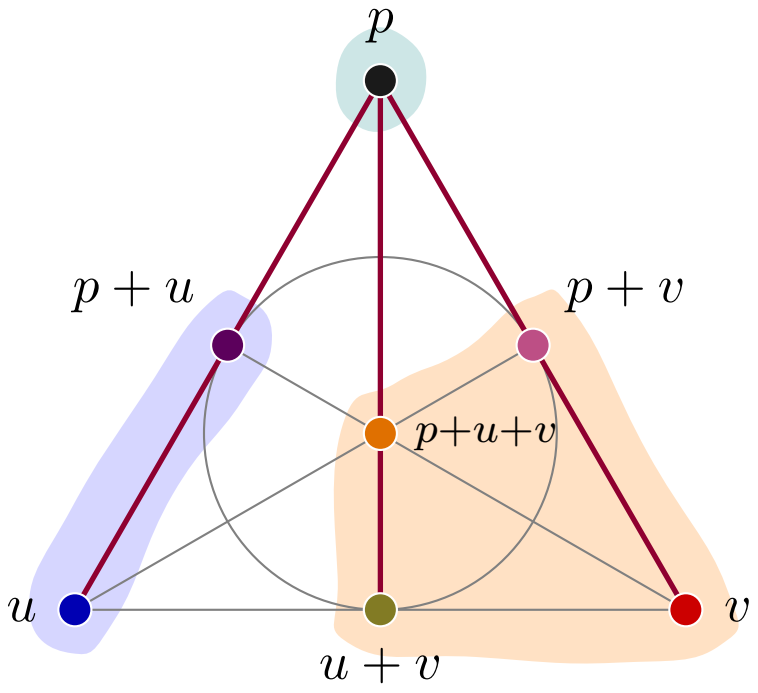

The three blocks partition $P$, so $|A|+|B|+|C|=N$. Since $A$ is the
largest of the seven color classes, we have $|A|\ge N/7$, and
\Cref{lem:fanobalance}(ii) gives $|A|\le N/3$. The colors of $A\cup B$ lie on
one Fano line, so \Cref{lem:fanobalance}(iii) gives $|A|+|B|\le 2N/3$. It
follows that $|C|\ge N/3$. Since $B$ is the heaviest of the three pairs,
$|B|\ge (N-|A|)/3\ge 2N/9\ge N/7$. Also,
$N\le |A|+3|B|\le 4\max\{|A|,|B|\}$, so $\max\{|A|,|B|\}\ge N/4$.
Together with $|C|\ge N/3$ and $\min\{|A|,|B|\}\ge N/7$, this gives
lower bounds of $N/3$, $N/4$, and $N/7$ on the three block sizes in
decreasing order.
Retaining $\lfloor N/3\rfloor$, $\lfloor N/4\rfloor$, and
$\lfloor N/7\rfloor$ points from the three blocks in that order gives
the required $3$-partite hole.
\end{proof}

\Needspace{5\baselineskip}
The three block sizes determine the dimensions of the rectangular product in \Cref{lem:unequal-threehole}.

\begin{lemma}\label{thm:fanoplc}
Let $I=(P,\F)$ be a \textsc{Point Line Cover} instance, where
$P\subseteq\mathbb Q^d$ consists of $n$ distinct points with $d\ge2$ and
$\F$ is a supplied family of affine lines. Then the cover polynomial
$C_{P,\F}(z)$ can be computed in time $2^{\rho n+o(n)}\poly(|I|)$,
where~\mbox{$\rho=1-1/3-1/4-1/7+\omega(1/3,1/4,1/7)$}.
\end{lemma}
\begin{proof}
By the projection in \Cref{lem:projection}, it suffices to consider $d=2$.

We may assume that $n$ is a multiple of three and $n\ge9$. Otherwise,
we handle smaller instances by \Cref{lem:cover-ie} or pad with one or
two points on a new candidate line that avoids all original points.
The added points lie on no original candidate line, so the new line
is forced. Padding increases each cover size by one and multiplies the
cover polynomial by $z$.

Let $q=n/3$. We check in polynomial time whether more than $2q$ points
lie on a common line (possibly outside the candidate family). If so,
apply \Cref{lem:linecore} with $k=2q+1$.
This takes $2^{n/3+O(1)}\poly(|I|)$ time. Otherwise, apply
\Cref{lem:fanohole} to the full point set. With the
resulting blocks, \Cref{lem:unequal-threehole} computes the cover
polynomial in
$2^{(1-\frac13-\frac14-\frac17+\omega(\frac13,\frac14,\frac17))n+o(n)}\poly(|I|)$
time and exponential space.
\end{proof}

\begin{remark*}
The block-size proportions $(a,b,c)=(1/3,1/4,1/7)$ were chosen to satisfy
$c(a+b)\le ab$, so that the rectangular matrix multiplication bound
in~\cite{amanov,uznanski-matmul} applies and gives
$\omega(1/3,1/4,1/7)=1/3+1/4$.
In the proof of \Cref{lem:fanohole}, we first partition $P$ into three
parts and then retain a prescribed number of points from each part to
form the final blocks. Depending on the available bounds for
$\omega(a,b,c)$, we might choose other block sizes for
\Cref{lem:unequal-threehole}.
\end{remark*}

\Cref{thm:hdlines,thm:fanoplc} together prove \Cref{thm:introplc}.

\section{From geometric partitions to many-part holes}\label{sec:geo}

In this section, we prove \Cref{thm:introgeo} on covering points by
semialgebraic sets of fixed description complexity, as defined below.

\begin{definition}[Semialgebraic sets and description complexity]
\label{def:semialgebraic}
A set $S\subseteq\R^d$ is \emph{semialgebraic} if there exist finitely many
polynomials $f_1,\ldots,f_r$ in $d$ variables and a Boolean function
$\Psi\colon\{-1,0,1\}^r\to\{0,1\}$ such that, for every $x\in\R^d$,
\[
x\in S
\quad\Longleftrightarrow\quad
\Psi\bigl(\operatorname{sgn} f_1(x),\ldots,\operatorname{sgn} f_r(x)\bigr)=1.
\]
Here $\operatorname{sgn}$ takes the values $-1$, $0$, and $1$ for
negative, zero, and positive inputs, respectively.

The set $S$ has \emph{description complexity at most $(s,b)$} if this
representation can be chosen with $r\le s$ and each $f_i$ of total degree
at most $b$.
\end{definition}

For example, the part of the filled ellipse $x_1^2+x_1x_2+x_2^2\le 1$
with $x_2\ge 0$ has description complexity at most $(2,2)$. Take
$f_1(x)=x_1^2+x_1x_2+x_2^2-1$ and $f_2(x)=x_2$. Writing
$\sigma_i=\operatorname{sgn} f_i(x)$ for $i=1,2$, the Boolean function is
$\Psi(\sigma_1,\sigma_2)=(\sigma_1\in\{-1,0\})\land(\sigma_2\in\{0,1\})$.

We restate \Cref{thm:introgeo} below for convenience.

\geometricCover*

The main idea is as follows.
For a constant $\alpha>0$ to be chosen, call a candidate \emph{$\alpha$-rich},
or simply \emph{rich}, if it contains at least $\alpha n$ input points.
The set of all covers can be partitioned into those that use a rich
candidate and those that use only non-rich candidates. We compute the
cover polynomial for each class and add the two polynomials.
The first case is simpler. Fixing a rich candidate leaves at most
$(1-\alpha)n$ points to cover, so it suffices to directly apply the standard
inclusion--exclusion formula to the residual instance. In the second case,
the central step is to construct a $q$-partite hole of width at least a
constant fraction of $n$ for the full point set and the non-rich
candidates. \Cref{thm:introhole} can then be applied.

\subsection{Covers containing a rich candidate}\label{subsec:rich}
The following lemma formalizes the decomposition and the computation
for the first case described above.

\begin{lemma}\label{lem:richcount}
Let $I=(U,\F)$ be a \textsc{Set Cover} instance on $n$ elements, and fix
$0<\alpha\le1$. Order the candidates of size at least
$\alpha n$ as $R_1,\ldots,R_k$. Let $\F_0$ consist of the other candidates,
and let $\F_i$ be obtained by removing the candidates $R_1,\ldots,R_i$
by index and restricting the remaining candidates to $U\setminus R_i$,
for $i\in[k]$. Then
\[
C_{U,\F}(z)=C_{U,\F_0}(z)+
  \sum_{i=1}^k z\,C_{U\setminus R_i,\F_i}(z).
\]
The term $\sum_{i=1}^k z\,C_{U\setminus R_i,\F_i}(z)$ can be computed in
$2^{(1-\alpha)n}\poly(|I|)$ time.
\end{lemma}
\begin{proof}
The first term counts covers that use only $\F_0$. For a cover whose first
rich candidate is $R_i$, the other selected indices form a cover of
$U\setminus R_i$ by $\F_i$. Conversely, every such residual cover extends
to a cover whose first rich candidate is $R_i$ by adding that index.
The added candidate contributes the factor $z$.

Each residual universe has at most $(1-\alpha)n$ elements, so the
corresponding polynomial can be computed in $2^{(1-\alpha)n}\poly(|I|)$
time using the inclusion--exclusion formula in \Cref{lem:cover-ie}.
Summing the polynomials over the at most $|\F|$ choices of $R_i$
gives the stated total time.
\end{proof}

\subsection{A geometric partition with an intersection bound}
We now consider only non-rich candidates.
To construct a $q$-partite hole, we seek a partition of the input points
such that every non-rich candidate misses at least one block. Moreover,
the partition should have a constant number of blocks, each with at
least a constant fraction of the points. To this end, we use Matou\v{s}ek's
simplicial partition theorem.

A \emph{simplicial partition} of a finite point set $X\subseteq\R^m$
consists of pairs $(V_i,\Delta_i)$, where the $V_i$ partition $X$ and
each $\Delta_i$ is a relatively open simplex containing $V_i$. The simplices may overlap,
and they may be lower-dimensional or unbounded. A hyperplane
\emph{crosses} $\Delta_i$ if it intersects $\Delta_i$ without fully
containing it. We use the following theorem, which
gives a simplicial partition with a small crossing bound that holds for
every hyperplane.

\begin{theorem}[Matou\v{s}ek's simplicial partition theorem~\cite{matousek}]
\label{thm:partition}
For fixed $m\ge2$, there is a constant $C_m$ such that for every $n$-point
set in $\R^m$ and integer $2\le t<n$, there exists a simplicial partition
$(V_i,\Delta_i)_{i=1}^q$ with
$t\le |V_i|\le 2t$ for every $i$. Every hyperplane crosses at most
$C_m(n/t)^{1-1/m}$ of the simplices. For bounded $n/t$, such a partition
can be constructed deterministically in polynomial time using exact
geometric operations.
\end{theorem}

\begin{figure}[!htbp]
\centering
\begin{minipage}[b]{.43\linewidth}
\centering
\begin{tikzpicture}[x=.95cm,y=.84cm,every node/.style={font=\small}]
\draw[teal!75!black,fill=teal!18,fill opacity=.72,semithick]
  (.16,.52)--(2.85,.64)--(1.12,2.80)--cycle;
\draw[blue!63!black,fill=blue!16,fill opacity=.65,semithick]
  (1.25,.34)--(3.74,.57)--(2.25,2.38)--cycle;
\draw[orange!76!black,fill=orange!22,fill opacity=.62,semithick]
  (2.04,2.57)--(4.37,2.65)--(3.25,4.48)--cycle;
\coordinate (VioletLeft) at (3.56,1.40);
\coordinate (VioletRight) at (5.46,1.40);
\coordinate (OliveLeft) at (4.00,.35);
\coordinate (OliveRight) at (5.57,.90);
\draw[semithick,gray!78!black] (-.12,1.40)--(5.66,1.40)
  node[right] {$h$};
\draw[violet!66!black,line width=1.25pt] (VioletLeft)--(VioletRight);
\draw[olive!80!black,line width=.9pt] (OliveLeft)--(OliveRight);
\foreach \x/\y in {.69/.92,1.08/2.20,1.29/1.49,1.74/.93}
  \filldraw[fill=teal!75!black,draw=white,line width=.37pt]
    (\x,\y) circle (2.0pt);
\foreach \x/\y in {1.83/.70,1.99/1.60,2.31/1.95,2.96/.82}
  \filldraw[fill=blue!63!black,draw=white,line width=.37pt]
    (\x,\y) ++(-1.8pt,-1.8pt) rectangle ++(3.6pt,3.6pt);
\foreach \x/\y in {2.68/2.85,3.18/3.77,3.35/3.05,3.73/2.98}
  \filldraw[fill=orange!76!black,draw=white,line width=.37pt]
    (\x,\y) ++(0,2.5pt)--++(2.5pt,-2.5pt)--++(-2.5pt,-2.5pt)
    --++(-2.5pt,2.5pt)--cycle;
\foreach \fraction in {.14,.38,.62,.86}
  \filldraw[fill=violet!66!black,draw=white,line width=.37pt]
    ($(VioletLeft)!\fraction!(VioletRight)$)
    ++(0,2.4pt)--++(2.3pt,-3.6pt)--++(-4.6pt,0)--cycle;
\foreach \fraction in {.14,.38,.62,.86}
  \filldraw[fill=olive!80!black,draw=white,line width=.37pt]
    ($(OliveLeft)!\fraction!(OliveRight)$)
    ++(0,2.55pt)--++(2.43pt,-1.76pt)--++(-.93pt,-2.85pt)
    --++(-3pt,0)--++(-.93pt,2.85pt)--cycle;
\node[text=teal!75!black] at (.79,2.83) {$\Delta_1$};
\node[text=blue!63!black] at (3.47,.22) {$\Delta_2$};
\node[text=orange!76!black] at (2.91,4.38) {$\Delta_3$};
\node[above,text=violet!66!black] at ($(VioletLeft)!.5!(VioletRight)$) {$\Delta_4$};
\node[text=olive!80!black] at (4.76,.05) {$\Delta_5$};
\end{tikzpicture}
\par\smallskip{\small (a) Two dimensions}
\end{minipage}\hfill%
\raisebox{.54cm}[0pt][0pt]{\textcolor{black!18}{\rule{.35pt}{3.95cm}}}%
\hfill%
\begin{minipage}[b]{.55\linewidth}
\centering
\begin{tikzpicture}[
  x={(1.155cm,.06cm)},y={(-.72cm,.65cm)},z={(.10cm,1.05cm)},
  every node/.style={font=\small},
  simplex edge/.style={line width=.66pt,line join=round},
  hidden edge/.style={densely dashed,thin,opacity=.55}
]
\coordinate (TealLeft) at (0,0,-1);
\coordinate (TealRight) at (2.15,0,-1);
\coordinate (TealBack) at (.58,1.8,-1);
\coordinate (TealTop) at (.75,.55,1.65);
\coordinate (BlueLeft) at (1.58,.11,-.84);
\coordinate (BlueRight) at (3.73,.11,-.84);
\coordinate (BlueBack) at (2.16,1.91,-.84);
\coordinate (BlueTop) at (2.33,.66,1.81);
\coordinate (OrangeLeft) at (3.71,1.34,.44);
\coordinate (OrangeRight) at (5.44,1.35,.44);
\coordinate (OrangeBack) at (3.99,2.78,.44);
\coordinate (OrangeTop) at (4.34,1.80,2.20);
\coordinate (VioletLeft) at (.90,.46,2.63);
\coordinate (VioletRight) at (2.48,.50,2.63);
\coordinate (OliveLeft) at (3.52,-.29,0);
\coordinate (OliveRight) at (4.34,-.37,0);
\coordinate (OliveTop) at (4.13,1.18,0);
\foreach \tone/\fraction in {Teal/{1/2.65},Blue/{.84/2.65}}{
  \foreach \corner in {Left,Right,Back}{
    \coordinate (\tone Cut\corner)
      at ($(\tone\corner)!\fraction!(\tone Top)$);
  }
}
\foreach \tone/\paint/\edge in {Blue/blue/blue!63!black,Teal/teal/teal!75!black}{
  \path[fill=\paint!17,fill opacity=.65]
    (\tone Left)--(\tone Right)--(\tone CutRight)--(\tone CutLeft)--cycle;
  \path[fill=\paint!34,fill opacity=.69]
    (\tone Left)--(\tone Back)--(\tone CutBack)--(\tone CutLeft)--cycle;
  \draw[\edge,hidden edge] (\tone Right)--(\tone Back);
  \draw[\edge,simplex edge]
    (\tone CutRight)--(\tone Right)--(\tone Left)--(\tone Back)--(\tone CutBack)
    (\tone Left)--(\tone CutLeft);
}
\draw[fill=black!17,fill opacity=.46,draw=gray!55,thin]
  (-.32,-.58,0)--(4.49,-.58,0)--(4.49,2.25,0)--(-.32,2.25,0)--cycle;
\node[below left,text=gray!75!black] at (4.49,-.58,0) {$H$};
\draw[olive!80!black,simplex edge,fill=olive!18,fill opacity=.75]
  (OliveLeft)--(OliveRight)--(OliveTop)--cycle;
\foreach \tone/\paint/\edge/\base in {
    Orange/orange/orange!76!black/{},Blue/blue/blue!63!black/Cut,
    Teal/teal/teal!75!black/Cut}{
  \path[fill=\paint!17,fill opacity=.65]
    (\tone\base Left)--(\tone\base Right)--(\tone Top)--cycle;
  \path[fill=\paint!34,fill opacity=.69]
    (\tone\base Left)--(\tone\base Back)--(\tone Top)--cycle;
  \draw[\edge,simplex edge]
    (\tone\base Right)--(\tone Top)--(\tone\base Back)
    (\tone\base Left)--(\tone Top);
}
\draw[orange!76!black,hidden edge] (OrangeRight)--(OrangeBack);
\draw[orange!76!black,simplex edge] (OrangeRight)--(OrangeLeft)--(OrangeBack);
\draw[violet!66!black,line width=.9pt] (VioletLeft)--(VioletRight);
\foreach \tone in {Blue,Teal}{
  \draw[gray!75,hidden edge] (\tone CutBack)--(\tone CutRight);
  \draw[gray!75!black,line width=.5pt,line join=round]
    (\tone CutBack)--(\tone CutLeft)--(\tone CutRight);
}
\foreach \x/\y/\z in {.513/.499/-.762,1.280/.484/-.576,
    .705/.657/.086,.793/.557/.643}
  \filldraw[fill=teal!75!black,draw=white,line width=.37pt]
    (\x,\y,\z) circle (2.0pt);
\foreach \x/\y/\z in {1.76/.22/-.71,3.082/.470/-.495,
    2.598/.560/.114,2.349/.842/.432}
  \filldraw[fill=blue!63!black,draw=white,line width=.37pt]
    (\x,\y,\z) ++(-1.8pt,-1.8pt) rectangle ++(3.6pt,3.6pt);
\foreach \x/\y/\z in {4.079/1.743/.598,4.703/1.735/.722,
    4.243/1.875/1.162,4.342/1.799/1.531}
  \filldraw[fill=orange!76!black,draw=white,line width=.37pt]
    (\x,\y,\z) ++(0,2.5pt)--++(2.5pt,-2.5pt)--++(-2.5pt,-2.5pt)
    --++(-2.5pt,2.5pt)--cycle;
\foreach \fraction in {.14,.38,.62,.86}
  \filldraw[fill=violet!66!black,draw=white,line width=.37pt]
    ($(VioletLeft)!\fraction!(VioletRight)$)
    ++(0,2.4pt)--++(2.3pt,-3.6pt)--++(-4.6pt,0)--cycle;
\foreach \basefraction/\heightfraction in {.20/.19,.78/.27,.65/.61,.37/.76}{
  \coordinate (OliveBase) at ($(OliveLeft)!\basefraction!(OliveRight)$);
  \filldraw[fill=olive!80!black,draw=white,line width=.37pt]
    ($(OliveBase)!\heightfraction!(OliveTop)$)
    ++(0,2.55pt)--++(2.43pt,-1.76pt)--++(-.93pt,-2.85pt)
    --++(-3pt,0)--++(-.93pt,2.85pt)--cycle;
}
\node[above,text=teal!75!black] at (TealTop) {$\Delta_1$};
\node[above,text=blue!63!black] at (BlueTop) {$\Delta_2$};
\node[above,text=orange!76!black] at (OrangeTop) {$\Delta_3$};
\node[above,text=violet!66!black] at ($(VioletLeft)!.5!(VioletRight)$) {$\Delta_4$};
\node[above right,text=olive!80!black] at ($(OliveTop)!.34!(OliveRight)$) {$\Delta_5$};
\end{tikzpicture}
\par\smallskip{\small (b) Three dimensions}
\end{minipage}
\caption{Simplicial partitions in two and three dimensions. Point markers
distinguish the disjoint blocks $V_i\subseteq\Delta_i$. The simplices may overlap. The
line $h$ crosses $\Delta_1$ and $\Delta_2$, contains $\Delta_4$, and
misses $\Delta_5$. The plane $H$ crosses $\Delta_1$ and $\Delta_2$,
contains $\Delta_5$, and misses $\Delta_4$.}
\label{fig:simplicialpartition}
\end{figure}
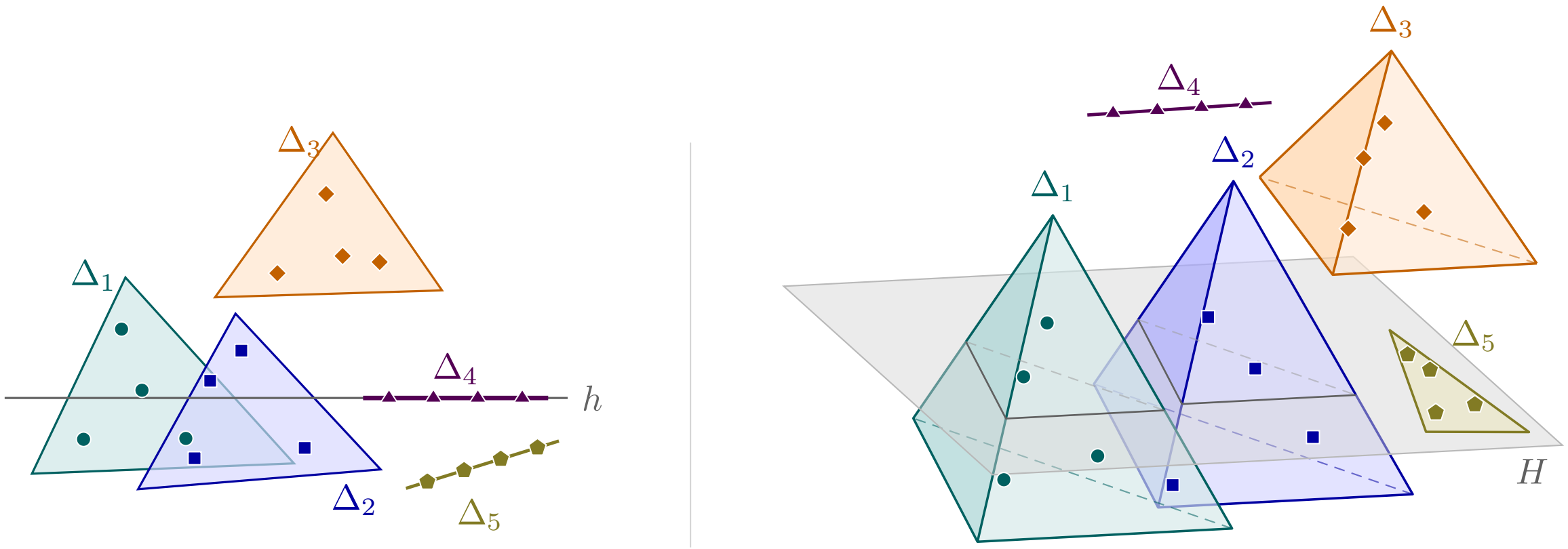

A hyperplane can contain an entire lower-dimensional simplex. All points
in the corresponding block then lie on the hyperplane, and the simplex
contributes zero to the crossing count. See \Cref{fig:simplicialpartition}
for examples.

To apply \Cref{thm:partition}, we first lift the input points so that
each defining polynomial of a semialgebraic candidate becomes an
affine-linear form in the lifted coordinates. Specifically, we use the
\emph{degree-$b$ Veronese map}~\cite{harris-algebraic-geometry,hartshorne-algebraic-geometry}
$\phi_b\colon\R^d\to\R^m$, where
$m=\binom{d+b}{b}-1$ is the number of nonconstant monomials of total
degree at most $b$ in $d$ variables.
For $x=(x_1,\ldots,x_d)$, the coordinates of $\phi_b(x)$ are the values
$x_1^{e_1}\cdots x_d^{e_d}$ for all tuples of nonnegative integers
$(e_1,\ldots,e_d)$ with $1\le e_1+\cdots+e_d\le b$, listed in a fixed order.
Thus, for every $d$-variate polynomial $f$ of total degree at most $b$,
there is an affine-linear form $f_L\colon\R^m\to\R$ such that
$f(x)=f_L(\phi_b(x))$.
For example, when $d=b=2$, we have $m=5$ and can take
$\phi_2(x_1,x_2)=(x_1,x_2,x_1^2,x_1x_2,x_2^2)$.
Under this map, the conditions $x_1^2+x_1x_2+x_2^2\le 1$
and $x_2\ge 0$ become $y_3+y_4+y_5\le 1$ and $y_2\ge 0$, respectively,
where $y=\phi_2(x)$.

With this lifting and \Cref{thm:partition}, we prove the following lemma.

\begin{figure}[htbp]
\centering
\begin{tikzpicture}[x=1cm,y=1cm,every node/.style={font=\small}]
\fill[black!7] (-.2,-1.15) rectangle (10.1,0);
\draw[teal!75!black,fill=teal!18,fill opacity=.72,semithick]
  (0,-.95)--(2.25,-.95)--(1.12,.59)--cycle;
\draw[blue!63!black,fill=blue!16,fill opacity=.65,semithick]
  (2.7,-.94)--(5,-.94)--(3.9,1.04)--cycle;
\draw[orange!76!black,fill=orange!22,fill opacity=.62,semithick]
  (5.35,.22)--(7.45,.22)--(6.45,1.16)--cycle;
\draw[semithick,gray!78!black] (-.2,0)--(10.1,0) node[right] {$h$};
\draw[violet!66!black,line width=1.05pt] (7.83,0)--(9.96,0);
\foreach \x/\y in {.72/-.61,1.12/-.22,1.55/-.65}
  \filldraw[fill=teal!75!black,draw=white,line width=.37pt]
    (\x,\y) circle (2.0pt);
\foreach \x/\y in {3.5/-.49,3.85/0,4.01/.34}
  \filldraw[fill=blue!63!black,draw=white,line width=.37pt]
    (\x,\y) ++(-1.8pt,-1.8pt) rectangle ++(3.6pt,3.6pt);
\foreach \x/\y in {6.05/.43,6.43/.82,6.76/.44}
  \filldraw[fill=orange!76!black,draw=white,line width=.37pt]
    (\x,\y) ++(0,2.5pt)--++(2.5pt,-2.5pt)--++(-2.5pt,-2.5pt)
    --++(-2.5pt,2.5pt)--cycle;
\foreach \x in {8.15,8.85,9.58}
  \filldraw[fill=violet!66!black,draw=white,line width=.37pt]
    (\x,0) ++(0,2.4pt)--++(2.3pt,-3.6pt)--++(-4.6pt,0)--cycle;
\foreach \x/\lab in {1.12/full,3.85/partial,6.45/missed,8.9/full}
  \node at (\x,-1.43) {\lab};
\end{tikzpicture}
\caption{Blocks for the closed lower halfplane with boundary $h$.
The first simplex is crossed even though its block is full. The partial
block forces a crossing. The last block lies in a segment contained in
$h$, so the block is full and the segment contributes zero to the crossing
count.}
\label{fig:blockcontacts}
\end{figure}
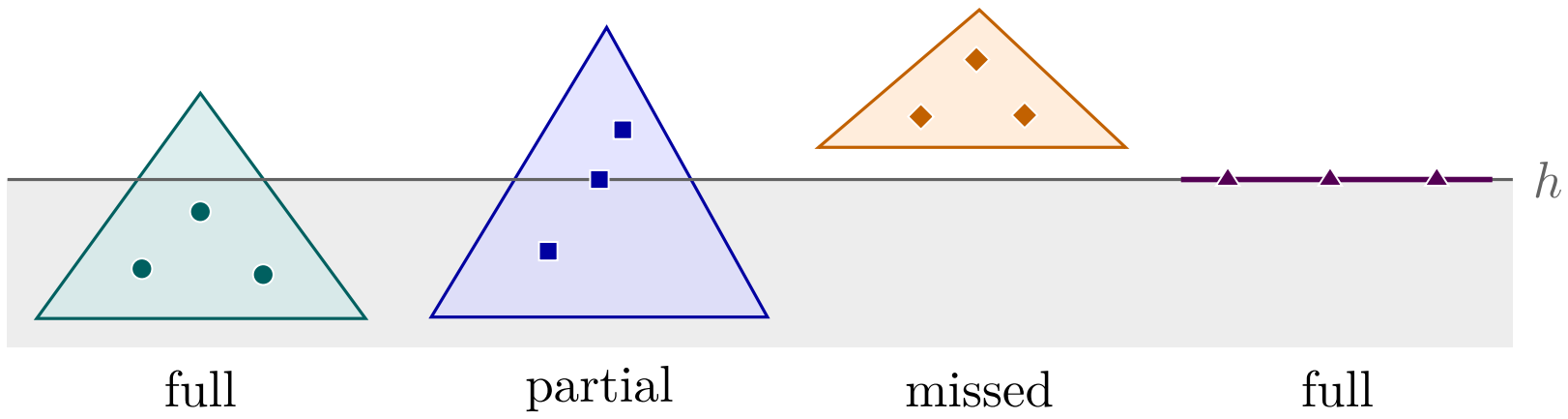

\Needspace{6\baselineskip}
\begin{lemma}\label{lem:contacts}
Let $d,s,b\ge1$ be integers, let $P\subseteq\R^d$ be a set of $n$ points,
and let $2\le t<n$ be an integer.
There is a partition of $P$ into blocks $V_1,\ldots,V_q$ with
$t\le |V_i|\le 2t$ for every $i$ such that every semialgebraic set $S$
of description complexity at most $(s,b)$, with trace $F=P\cap S$,
meets at most
\[
s C_m(n/t)^{1-1/m}+|F|/t
\]
blocks, where $m=\max\{2,\binom{d+b}{b}-1\}$ and $C_m$ is the constant
in \Cref{thm:partition}. For fixed $d,s,b$ and bounded $n/t$, the partition
can be constructed in polynomial time.
\end{lemma}
\begin{proof}
Let $Y=\phi_b(P)$ and apply \Cref{thm:partition} to $Y$ with minimum
block size $t$. If $d=b=1$, the lift has dimension $1$. To apply the
theorem with $m=2$, we first append a zero coordinate to each point
of $Y$ and extend each form $f_L$ to ignore the added coordinate,
retaining the notation $\phi_b$ and $f_L$.
The lifting retains the original coordinates, so the points of $Y$
correspond bijectively to those of $P$. Pulling the blocks back to $P$
gives $V_1,\ldots,V_q$ with the same block sizes. For fixed $d,b$, the
lifting takes polynomial time, and so does the partition step for
bounded $n/t$.

Fix a semialgebraic set $S$ of description complexity at most $(s,b)$
and write $F=P\cap S$.
Call a block \emph{full} if all its points lie in $F$, and \emph{partial}
if it contains both a point of $F$ and a point outside $F$.
See \Cref{fig:blockcontacts} for an illustration.
Every block that meets $S$ is either full or partial, so we bound the
number of blocks of each type separately. There are at most $|F|/t$
full blocks because each contains at least $t$ points.

For a partial block $V_i$, choose $x\in V_i\cap F$ and $y\in V_i\setminus F$.
Since membership in $S$ is determined by the signs of at most $s$ defining
polynomials, some defining polynomial $f$ has different signs at $x$
and $y$. Since $\phi_b(V_i)\subseteq\Delta_i$, the lifted points
$\phi_b(x)$ and $\phi_b(y)$ both lie in $\Delta_i$. By the lifting
identity, $f_L$ has different signs at these points, so it is nonconstant.
Let $H$ be the hyperplane defined by $f_L=0$. At least one of the two
lifted points lies off $H$. If one lies on $H$, then $H$ meets $\Delta_i$.
Otherwise the two points lie on opposite sides of $H$, so $H$ meets
$\Delta_i$ by convexity. Hence $H$ crosses $\Delta_i$.
By \Cref{thm:partition}, each defining hyperplane crosses at most
$C_m(n/t)^{1-1/m}$ simplices. Since each partial block gives rise to
at least one crossing and there are at most $s$ defining hyperplanes,
there are at most $sC_m(n/t)^{1-1/m}$ partial blocks. Combining the bounds
for full and partial blocks proves the claimed bound.
\end{proof}

\subsection{Extracting the hole}\label{subsec:allblocks}

If the bound in \Cref{lem:contacts} is less than the number $q$ of blocks for every candidate,
each candidate misses a block. Keeping $t$ points from each block then
gives a $q$-partite hole of width $t$.
The number of blocks grows linearly in $n/t$, and the bound
$sC_m(n/t)^{1-1/m}$ on partial blocks grows sublinearly.
For a non-rich candidate $S$, the bound $|P\cap S|/t$ on full blocks is
less than $\alpha n/t$, so taking $n/t$ large and $\alpha$ small can ensure
that every non-rich candidate misses a block.
With these observations, we are ready to prove \Cref{thm:introgeo}.

\Needspace{6\baselineskip}
\begin{proof}[Proof of \Cref{thm:introgeo}]
We may assume distinct input points and write $n=|P|$.
Fix an integer $r\ge8$ with $(sC_m+1)r^{-1/m}<1/2$,
where $m$ and $C_m$ are as in \Cref{lem:contacts}, and set $\alpha=r^{-1/m}$.
For $n<4r$, use standard inclusion--exclusion in polynomial time.
Otherwise, \Cref{lem:richcount} counts covers with a rich candidate in
$2^{(1-\alpha)n}\poly(|I|)$ time. It remains to compute the cover polynomial
for the non-rich candidates.

Apply \Cref{lem:contacts} to partition $P$
with minimum block size $t=\lfloor n/r\rfloor$.
Then $n/(2r)\le t\le n/r$. Set $\rho=n/t$. Then $r\le\rho\le2r$.
Since the $q$ blocks partition $P$ and each block has between $t$ and $2t$
points, we have $qt\le n\le 2qt$.
Equivalently, $\rho/2\le q\le\rho$. For each non-rich candidate $S$ with trace $F=P\cap S$,
the bound in \Cref{lem:contacts} satisfies
\[
 sC_m\rho^{1-1/m}+|F|/t
 \;<\;\rho(sC_m\rho^{-1/m}+\alpha)
 \;\le\;\rho(sC_m+1)r^{-1/m}
 \;<\;\rho/2\;\le\;q.
\]
The first inequality follows from $|F|<\alpha n=\alpha\rho t$ because
$S$ is non-rich. The second uses $\rho\ge r$, so that
$\rho^{-1/m}\le r^{-1/m}$, and $\alpha=r^{-1/m}$. The third inequality uses
$(sC_m+1)r^{-1/m}<1/2$, and the last is the lower bound on $q$ established above.

We then trim each block to $t$ points, obtaining a $q$-partite hole of
width $t$. By \Cref{thm:introhole}, we can compute the cover polynomial
for the non-rich candidates in $2^{n-\kappa_qt+o(n)}\poly(|I|)$ time.
Combining this with the running time $2^{(1-\alpha)n}\poly(|I|)$ for the
rich-candidate case from \Cref{lem:richcount} and using
$t=\lfloor n/r\rfloor$, we obtain a total running time of
\[
2^{(1-\min\{\alpha,\kappa_q/r\})n+o(n)}\poly(|I|).
\]
We have $q\le\rho\le 2r$, and both $r$ and $\alpha$ are constants
depending only on $d,s,b$. Since $\kappa_q>0$ for every possible $q$,
there exists a constant $\delta_{d,s,b}>0$ depending only on $d,s,b$
such that $\min\{\alpha,\kappa_q/r\}\ge\delta_{d,s,b}$ for every such $q$.
This proves the theorem.
\end{proof}

For binary-encoded rational points, the required hole can be found deterministically in polynomial bit time from the point coordinates and the candidate traces. Appendix~\ref{app:rational-blocks} gives the construction.

\section{Geometric applications}\label{sec:extensions}

\subsection{How many points can we cover with \texorpdfstring{$k$}{k} lines?}
Suppose that covering all the points takes eleven lines. How many points can we cover with ten? \Cref{cor:budget-lines} gives the same exponents as for covering every point, namely $7/8$ for real points and $6/7$ for rational points, even when the dimension is part of the input.

For a supplied family, we can also count how many choices of ten lines leave exactly two points uncovered. We use a variable $z$ to count chosen candidates and a second variable $y$ to count missed points. A selection of $i$ candidates missing $j$ points then contributes $z^iy^j$. For a budget $k$, the answer is $n-j$ for the smallest $j$ having a nonzero coefficient at some $z^iy^j$ with $i\le k$.

\begin{corollary}\label{cor:profile}
For each $k$ and each $0\le j\le n$, one can count the indexed selections of $k$ candidates that miss exactly $j$ elements. With a supplied $q$-partite hole the time bound is that of \Cref{thm:introhole}. For a supplied geometric family it is that of \Cref{thm:introgeo}. In particular it gives the maximum number of elements coverable with each cardinality budget.
\end{corollary}
\begin{proof}
For an index set $J$ write $D(J)$ for the elements it misses, and for $T\subseteq U$ let $m(T)$ be the number of candidates avoiding $T$. Since $\sum_{T\subseteq D(J)}(y-1)^{|T|}=y^{|D(J)|}$, summing over $J$ gives
\[
 \sum_J z^{|J|}y^{|D(J)|}
 =\sum_{T\subseteq U}(y-1)^{|T|}(1+z)^{m(T)} .
\]
Replace each sign $(-1)^{|X|}$ in \eqref{eq:master} by $(y-1)^{|X|}$, including the outside mask. The same factors omit the same variables. In the geometric case, a selected first rich candidate covers all points in its trace, so the missed elements are exactly those missed on its residual universe. Thus the partition of subfamilies in \Cref{lem:richcount} still applies.

If several geometric input points coincide, work on distinct locations and give a location $u$ its original multiplicity $w_u$. Use $\prod_{u\in T}(y^{w_u}-1)$ in place of $(y-1)^{|T|}$. For a fixed $J$ the sum over $T\subseteq D(J)$ is then $\prod_{u\in D(J)}y^{w_u}$, as required. This weight still factors over blocks and outside elements. The richness threshold and the partition may use the number of distinct locations, which is at most $n$.

For exact decoding, let $M$ denote the number of indexed candidates and take $z=B_0=2^{M+1}$ and $y=B_0^{M+1}$. The pair $(k,j)$ occupies digit $k+(M+1)j$ in base $B_0$. Each coefficient is smaller than $B_0$, and all entries and their products have polynomial bit length since $k\le M$ and $j\le n$. The signed binary evaluation from \Cref{thm:introhole} therefore has the same exponential cost. For a budget $b$, take the least $j$ with a positive count for some $k\le b$ and return $n-j$.
\end{proof}

\begin{corollary}\label{cor:budget-lines}
Let $P$ consist of $n$ distinct points in $\R^d$, where $d\ge2$ is part of the input. For a supplied indexed family of affine lines, we can compute, for every $i,j$, the number of selections of $i$ lines that miss exactly $j$ points. The running time is $2^{7n/8+o(n)}\poly(|I|)$ for real points and $2^{6n/7+o(n)}\poly(|I|)$ for rational points, in the models of \Cref{thm:introplc}. Within the same bounds we can compute, for every budget $k$, the maximum number of points covered by at most $k$ lines, whether the lines are supplied or freely chosen.
\end{corollary}
\begin{proof}
Let $m$ be the number of supplied line indices. For $J\subseteq\{1,\ldots,m\}$ let $d(J)$ be the number of points missed by $J$, and put $\Phi(z,y)\coloneqq\sum_J z^{|J|}y^{d(J)}$. For each input point $p$ we choose a line through $p$ containing no other input point. Among the $n$ directions $(1,t,0,\ldots,0)$ with $0\le t<n$, each other point rules out at most one. Thus the lines can be constructed in polynomial time and have rational descriptions on rational input.

For $0\le r\le n$, we add $r$ indexed copies of each of these lines to the supplied family. Let $C_r(z)$ be the ordinary cover polynomial of the augmented instance and put $A_r\coloneqq(1+z)^r$. Fix a selection $J$ of original indices that misses $j$ points. At each of the $n-j$ covered points, an arbitrary subset of the new indices may be chosen. At each missed point, at least one of its new indices must be chosen. Hence, for $z>0$,
\[
 C_r(z)=\sum_J z^{|J|} A_r^{n-d(J)}(A_r-1)^{d(J)}
       = A_r^n \Phi(z,1-A_r^{-1}).
\]
We fix $z\coloneqq 2^{m+1}$. By \Cref{thm:introplc}, $n+1$ calls on the same $n$ points give $C_r(z)$ for $0\le r\le n$. The arguments $1-A_r^{-1}$ are distinct, so these evaluations determine the polynomial $\Phi(z,y)$ of degree at most $n$ in $y$ by rational interpolation. Each coefficient of $z^iy^j$ in the original bivariate polynomial is at most $2^m<z$. Thus the base-$z$ digits of each coefficient of the interpolated polynomial recover all counts for that $j$. Each augmented family has at most $m+n^2$ indices. The values $C_r(z)$ are at most $(1+z)^{m+n^2}$, and the numerators and denominators of the interpolation arguments have $O(n(m+1)+1)$ bits. Exact interpolation and digit extraction therefore take polynomial bit time.

For each budget $k$, the least $j$ with a positive count for some $i\le k$ gives optimum coverage $n-j$. For freely chosen lines and $n\ge2$, every line covering only one input point can be replaced by a pair-determined line through that point. Discarding empty lines and repeated replacements preserves the budget and every previously covered point. The at most $\binom n2$ pair-determined lines therefore suffice for optimization. The cases $n\le1$ are immediate.
\end{proof}

\subsection{Supplied covering objects}
 For supplied objects we can apply \Cref{thm:introgeo} directly. For freely placed objects we must first construct a finite family that attains the same optimum. In both cases a \emph{trace} is the set of input points contained in an object.
\begin{corollary}\label{cor:geometry}
Fix the ambient dimension and the description complexity. For finite supplied families of affine subspaces, hyperplanes, balls or disks, fixed-facet polytopes, bounded-degree algebraic zero sets, and fixed-size Boolean combinations of polynomial inequalities, minimum-cardinality covering and indexed counting admit $2^{(1-\delta)n+o(n)}\poly(|I|)$-time algorithms for some class-dependent $\delta>0$.
\end{corollary}
\begin{proof}
Each class has a fixed-complexity semialgebraic description; apply \Cref{thm:introgeo}. For affine subspaces of varying dimension at most $d-1$, use at most $d$ linear equalities, and pad with tautologies if necessary.
\end{proof}

\subsection{Freely placed objects and red-blue covering}
We now consider covering points with freely placed objects. To apply \Cref{thm:introgeo}, we first need to replace the infinitely many possible placements by a finite family of candidates that realizes the same subsets of the input points. We illustrate this step with unit disks before extending it to more general semialgebraic families.

Given $n$ blue points and $m$ red points in the plane, how many closed unit disks do we need to cover every blue point while avoiding every red point? For rational input, we can find a minimum cover or report infeasibility in $2^{(1-\delta)n+o(n)}\poly(|I|)$ time for an absolute $\delta>0$. Only the blue points enter the exponent.
To find the possible placements, consider the plane of disk centers. A disk centered at $x$ covers an input point $p$ exactly when $x$ belongs to the closed unit disk centered at $p$. We draw the unit circles about all distinct red and blue input locations. Within each relatively open cell of their arrangement, every center covers the same input points. We keep one center per cell, including edges and vertices, since a blue point may be covered on the boundary. We discard a center if its disk contains any red point, including on the boundary. Two distinct circles meet at most twice, so the arrangement gives $O((n+m+1)^2)$ representatives. Every admissible disk has a representative covering the same blue points. The resulting finite cover instance has universe the $n$ blue points. \Cref{cor:param-cover,cor:redblue} give the general construction and its computational model.

For unit disks, filtering out centers that cover a red point also permits a comparison with the supplied-disk algorithm of Marx and Pilipczuk~\cite{marxpilipczuk}. Among the surviving centers, we keep one disk per distinct blue trace. The arrangement of the $n$ blue unit circles alone has $O((n+1)^2)$ cells, so at most this many disks remain, independently of the number of red points. For optimum size $k$, their algorithm takes $(n+1)^{O(\sqrt{k})}$ time after polynomial preprocessing in their model. The trace construction above also applies to the other fixed-complexity families below.

\subparagraph*{Effective parametrized families.}\label{subsec:moreapplications}
Let $\mathcal S=\{S_a:a\in\mathcal A\subseteq\R^k\}$ be a family of
regions in $\R^d$, where $d$ and the parameter dimension $k$ are
fixed.  Assume membership $p\in S_a$ is determined by a fixed Boolean
combination of a constant number of polynomial sign conditions in
$(p,a)$, each of fixed degree, and that the admissible parameter domain
has a fixed, effectively given semialgebraic description. For the bit bound, the fixed coefficients are rational or real algebraic with exact representations.

\begin{lemma}
\label{lem:param-traces}
For a family as above and $n$ rational input points $P$, one can
construct, using fixed-dimensional real-algebraic sign decomposition,
a family of $n^{O_{\mathcal S}(1)}$ representatives $S_{a_1},\ldots,S_{a_M}$
such that
\[
 \{P\cap S_{a_i}:1\le i\le M\}
   =\{P\cap S_a:a\in\mathcal A\}.
\]
The construction is polynomial in the binary input length for a fixed
family with these coefficient representations.
\end{lemma}
\begin{proof}
For each $p\in P$, substitute its coordinates into the defining
incidence predicates.  This produces a constant number of
bounded-degree polynomials in the fixed $k$-dimensional parameter
space.  The realizable ternary sign patterns of all $O(n)$ such
polynomials can be enumerated and sampled in $n^{O_{\mathcal S}(1)}$
time by standard fixed-dimensional sign-condition methods
\cite{bpr}. Include the domain-defining polynomials in the same sign decomposition. Keep precisely the samples whose signs satisfy the domain formula. This also samples admissible placements that lie entirely on a boundary.
On each pattern, the membership decision for every input point is
fixed, including boundary equalities.  Consequently these samples
realize every attainable trace and no unattainable trace.
\end{proof}

\begin{corollary}
\label{cor:param-cover}
For each fixed effective parametrized family $\mathcal S$ satisfying
\Cref{lem:param-traces}, there is a constant $\delta_{\mathcal S}>0$
such that the minimum number of freely chosen members of $\mathcal S$
covering $n$ rational points can be found in
\[
 2^{(1-\delta_{\mathcal S})n+o(n)}\poly(|I|)
\]
time. A minimum cover can be returned as a list of placement parameters.
\end{corollary}
\begin{proof}
Apply \Cref{lem:param-traces} to replace the continuous family by
polynomially many representatives of the same coverage traces.
Each sample has a real-algebraic representation of polynomial bit length and bounded degree in fixed dimension \cite{bpr}. Evaluate its incidences with the rational points to obtain its trace. The rational block search in Appendix~\ref{app:rational-blocks} uses the lifted input points and these traces. Thus \Cref{thm:introgeo} applies even when a representative has irrational coordinates.  A cover by arbitrary
objects can be replaced trace by trace by these representatives,
without increasing its size. Conversely every representative is an admissible placement. These two inequalities give equality of the optimum values.
\end{proof}

\subparagraph*{Concrete shape families.}
\Cref{tab:other-geometry} gives examples. For instance, covering points by freely translated unit disks uses the two coordinates of a disk center as parameters. For a rectangle of prescribed side lengths, the lower-left corner plays the same role.
\begin{table}[htbp]
\centering\small
\caption{Examples covered by the geometric covering theorem.  The
running time for each nontrivial listed model is
$2^{(1-\delta)n+o(n)}\poly(|I|)$ for a family-dependent $\delta>0$.}
\label{tab:other-geometry}
\begin{tabularx}{\linewidth}{@{}p{.43\linewidth}X@{}}
\toprule
Covering objects & Model and finite-family reduction \\
\midrule
Disks, balls, boxes, fixed-facet polytopes & Supplied finite family; each object has a fixed-complexity sign description.\\
Unit disks and fixed-radius balls & Freely translated; sample the centre-parameter sign arrangement.\\
Fixed-width strips and fixed-radius annuli & Freely positioned (and, for strips, oriented); bounded-dimensional semialgebraic parameters.\\
Fixed-size axis-parallel rectangles and squares & Freely translated; in fixed dimension, use corner/placement parameters.\\
Rectangle and L-shape boundaries & Supplied families, or freely positioned objects with a fixed number of sides and a fixed combinatorial description.\\
Ellipse boundaries and bounded-degree algebraic curves & Supplied families, or effectively parametrized families of fixed degree.\\
Polygonal boundaries with at most $h$ sides & Fixed $h$, with a fixed valid combinatorial model and effectively specified vertices/placements.\\
Translations and rotations of a fixed semialgebraic template & Fixed-dimensional motion parameters (including rotation constraints).\\
Unions of at most $h$ elementary shapes & Fixed $h$ and fixed total semialgebraic complexity.\\
\bottomrule
\end{tabularx}
\end{table}

For a boundary in \Cref{tab:other-geometry}, an input point is covered when it lies on the boundary. For filled disks or rectangles, restrictions on size or placement matter. If the size and placement are both free, one sufficiently large object covers any finite point set.

\subparagraph*{Red-blue covering with forbidden points.}
Here each selected object must avoid every red point, and together the selected objects must cover every blue point. The red points determine which candidates we may use.

\begin{corollary}
\label{cor:redblue}
Fix an effectively parametrized semialgebraic shape family as in
\Cref{lem:param-traces}.  Given $n$ blue points $B$ and $m$ red points
$R$, the minimum number of admissible shapes needed to cover $B$,
where an admissible shape contains no point of $R$, can be computed
in time
\[
  2^{(1-\delta)n+o(n)}(n+m)^{O_{\mathcal S}(1)}
\]
for a family-dependent $\delta>0$ and fixed-dimensional exact
algebraic operations.  Examples include unit disks and fixed-size
axis-parallel rectangles.
\end{corollary}
\begin{proof}
Build the sign decomposition in parameter space using incidence
predicates for \emph{both} blue and red points.  There are $O(n+m)$
bounded-degree polynomials in a fixed number of parameters.  For every
realizable sign pattern, retain one representative only if it covers
no red point.  The retained polynomial-size candidate list therefore
contains an admissible representative for every attainable blue trace
of an admissible object.  Apply \Cref{thm:introgeo} with universe $B$.
Only its $n$ blue elements contribute to the exponential term.
\end{proof}

\subsection{Piercing rectangles and other objects}\label{subsec:piercing}
Given $n$ closed axis-parallel rectangles, how few points suffice to meet every rectangle? The coordinates of the rectangle sides give a finite set of possible piercing points. When the points are prescribed, let $m$ denote the length of the supplied list.

\begin{corollary}\label{cor:rectpiercing}
For $n$ closed axis-parallel rectangles, a minimum piercing set can be found in deterministic time $2^{(1-\delta_R)n+o(n)}\poly(|I|)$ for an absolute $\delta_R>0$. This holds with $m$ prescribed points and with freely chosen points. In the prescribed model the same bound counts indexed piercing subsets of every size.
\end{corollary}
\begin{proof}
Represent $[a,b]\times[c,d]$ by $(a,b,c,d)$. A candidate $(x,y)$ covers precisely those vectors satisfying $a\le x$, $x\le b$, $c\le y$, and $y\le d$. For supplied points, \Cref{thm:introgeo} therefore applies in dimension four. For free points there is also a direct discretization. Replace any solution point piercing a nonempty subfamily by the maximum left coordinate and the maximum bottom coordinate of its members. Both coordinates remain in every respective interval of that subfamily. The product of the two coordinate lists thus gives at most $n^2$ admissible points and preserves the optimum.
\end{proof}

In a piercing problem we are given objects $O_{a_1},\ldots,O_{a_n}$ and seek a smallest set of points meeting all of them. Regard the parameter vectors $a_i$ as the universe to cover. Each possible piercing point $x$ then supplies the region $T_x=\{a:x\in O_a\}$ in object parameter space.

\begin{corollary}\label{cor:dualhitting}
Fix an effective semialgebraic incidence relation between object parameters $a$ and point coordinates $x$ as in \Cref{lem:param-traces}. Minimum piercing of $n$ such objects can be solved deterministically in $2^{(1-\delta)n+o(n)}\poly(|I|)$ time for some family-dependent $\delta>0$, both for a supplied list of points and for points free in a fixed-complexity effective semialgebraic domain. For a supplied list the same time bound gives the number of indexed piercing subsets of each size.
\end{corollary}
\begin{proof}
For each fixed $x$, substituting its coordinates into the incidence formula gives a semialgebraic description of $T_x$ of the same bounded complexity.
For prescribed points $x_j$, give \Cref{thm:introgeo} one region $T_{x_j}$ for each index $j$. An index subset covers all $a_i$ exactly when its points pierce all input objects. Coincident object parameters impose the same requirement, while distinct candidate indices remain distinct choices. For free points apply \Cref{lem:param-traces} with $x$ as the placement parameter. Replacing each chosen point by the representative for its trace never increases the number of points. All representatives are feasible placements, which gives the reverse inequality for the optimum.
\end{proof}

\medskip\noindent\textbf{Axis-parallel boxes.}
The same argument applies in every fixed dimension $d$. A point $x$ pierces
$\prod_{i=1}^d[a_i,b_i]$ exactly when $a_i\le x_i\le b_i$ for every $i$.
These $2d$ linear inequalities give a saving $\delta_d>0$ by
\Cref{cor:dualhitting}. For freely chosen points the product of the $d$ lists
of lower endpoints gives at most $n^d$ candidates, by the coordinatewise
argument in the proof of \Cref{cor:rectpiercing}.
The geometric sweep in~\cite{piercingcompanion} finds a minimum piercing set in $2^{n/2+o(n)}\poly(|I|)$ time for rectangles and in $2^{c_3n+o(n)}\poly(|I|)$ time for boxes in $\mathbb R^3$, where $c_3\coloneqq(1+H_2(1/6))/2=0.825011\ldots$ and $H_2$ denotes binary entropy. Both bounds allow arbitrary aspect ratios and either supplied or freely chosen points. For supplied points in three dimensions, a separate sweep counts piercing subsets by their size and the number of boxes hit in $2^{34n/35+o(n)}\poly(|I|)$ time.

\begin{corollary}\label{cor:diskpiercing}
For $n$ closed planar disks of arbitrary radii, a minimum piercing set can be found in deterministic time $2^{(1-\delta_D)n+o(n)}\poly(|I|)$ for an absolute $\delta_D>0$. This holds with $m$ prescribed points and with freely chosen points. In the prescribed model the same bound counts indexed piercing subsets of every size.
\end{corollary}
\begin{proof}
A point $(x,y)$ pierces the disk with parameters $(a,b,r)$ exactly when $(a-x)^2+(b-y)^2\le r^2$. This is one quadratic inequality in the object parameters, so \Cref{cor:dualhitting} gives the bound. For free piercing we can see the finite reduction directly. Take one point from each relatively open face of the boundary arrangement, including its edges and vertices. Every point of a face pierces the same disks. Draw coincident circles only once and insert the centers of radius-zero disks as point cells, splitting an edge or face when necessary. Each pair of distinct circles meets at most twice, so there are $O(n^2)$ cells and hence $O(n^2)$ attainable traces.
\end{proof}

\medskip\noindent\textbf{Comparison for disks.}
For free piercing, Shahrokhi's algorithm for fat objects takes $n^{O(\sqrt{k})}$ time for planar disks, where $k$ is the optimum \cite{shahrokhi}. As $k\le n$, this is subexponential in $n$. For prescribed points the same dependence on $k$ follows in the exact-distance model of Marx and Pilipczuk \cite[Theorem~3.1]{marxpilipczuk}.

To see this, check first that every disk contains a candidate. Keep one candidate per nonempty trace, leaving $O(n^2)$ sites. Draw the segments joining each site to every disk center. Subdivide them at their endpoints, crossings, and endpoints of overlaps, and identify coincident vertices and edges. Give each edge its Euclidean length. In this polynomial-size planar graph, the distance between any site and any center equals their Euclidean distance. The joining segment gives the upper bound and the triangle inequality gives the lower bound.

Use each site as a zero-cost facility of radius zero. The client for disk $i$ is placed at its center and has prize one and sensitivity $r_i$. It is served precisely by the sites in the closed disk. Distinct sites have positive distance, so every site set satisfies the normality condition in the cited theorem. Try budgets in increasing order until all $n$ clients are served. This takes $n^{O(\sqrt{k})}\poly(|I|)$ time. Keeping one site per trace preserves the optimum. For the indexed counts of \Cref{cor:diskpiercing}, keep every index.

\subsection{Covering points in high dimension by planes and flats}\label{subsec:lowerflats}
Suppose our points lie in $\mathbb Q^{100}$ and we want to cover them with as few planes as possible. Applying \Cref{thm:introgeo} in dimension $100$ gives a saving that depends on $100$. Can we obtain the same saving as for covering points by planes in $\mathbb Q^3$? More generally, an \emph{affine $s$-flat} is an affine subspace of dimension $s$.

For planes, it suffices to preserve affine independence of every set of at most four input points. A group fits in a plane exactly when it contains no four affinely independent points. \Cref{lem:flatprojection} constructs a rational linear map to $\mathbb Q^3$ preserving these tests. Thus the same groups can be covered by one plane before and after projection. For $s$-flats, the corresponding test uses at most $s+2$ points and the target is $\mathbb Q^{s+1}$.

\begin{lemma}
\label{lem:flatprojection}
Fix an integer $s\ge1$. Given $n$ distinct rational points
$P\subseteq\mathbb Q^d$, where $d>s$, one can construct in time
polynomial in the input length a rational linear map
$\pi:\mathbb Q^d\to\mathbb Q^{s+1}$ such that for every list of at most $s+2$ distinct points $p_1,\ldots,p_h\in P$, the points $p_1,\ldots,p_h$ are affinely independent if and only if their images $\pi(p_1),\ldots,\pi(p_h)$ are affinely independent. In particular, for every $T\subseteq P$,
\[
 \dim\aff(T)\le s
 \quad\Longleftrightarrow\quad
 \dim\aff(\pi(T))\le s.
\]
In particular, the optimum number of affine $s$-flats covering $P$
equals the optimum number of hyperplanes covering $\pi(P)$.
\end{lemma}
\begin{proof}
It suffices to preserve affine independence for each subset of at most
$s+2$ points: any set of affine dimension greater than $s$ has an
affinely independent $(s+2)$-point subset. We describe an explicit
one-parameter family of maps.

For $v=(v_0,\ldots,v_{d-1})\in\mathbb Q^d$, let
$f_v(z)=\sum_{j=0}^{d-1}v_jz^j$ and put
\[
 \pi_t(v)=\bigl(f_v(t),f_v(t^2),\ldots,f_v(t^{s+1})\bigr),
 \qquad t\in\mathbb Z_{>0}.
\]
Fix a linearly independent family $v_1,\ldots,v_h$ of difference
vectors, where $1\le h\le s+1$. We claim that the determinant
$\det(f_{v_j}(t^i))_{1\le i,j\le h}$ is a nonzero polynomial in $t$.
Indeed, invertible rational column operations replace the independent
polynomials $f_{v_j}$ by a basis with distinct degrees. Ordering those
degrees increasingly, the product of their leading monomials has a
unique highest power of $t$ in the determinant, by the strict
rearrangement inequality. Thus the determinant is not identically zero.
Its degree is at most $(d-1)h(h+1)/2$.

For each affinely independent subset of size $h+1$, take the $h$ difference vectors from one of its points. At most
\[
  B=\sum_{h=1}^{s+1}\binom{n}{h+1}(d-1)h(h+1)/2
\]
integer values of $t$ are roots of any of the resulting nonzero determinants. Test $1,\ldots,B+1$ and keep the first value preserving every such independence. For fixed $s$, both the number of tests and the number of determinant checks are polynomial in $n+d$. The powers used in the map have bit length $O((s+1)d\log(B+2))$, so rational input gives polynomial bit complexity.
The image of a pair of distinct input points remains distinct.

Finally, a subset of points can be contained in an affine $s$-flat if
and only if its affine dimension is at most $s$. The established
equivalence therefore preserves precisely which point subsets can be
covered by a single freely chosen object. It preserves the optimum
covering cardinality, and a cover in the projected instance can be
lifted by taking the affine spans of its assigned original point sets
and extending them to $s$-flats.
\end{proof}

\begin{corollary}
\label{cor:flatambient}
For every fixed integer $s\ge1$ there exists $\delta_s>0$ such that,
for every $d>s$, the minimum number of affine $s$-flats covering $n$
rational points in $\mathbb Q^d$ can be computed in
\[
 2^{(1-\delta_s)n+o(n)}\poly(|I|)
\]
time. The constant $\delta_s$ depends only on $s$, not on the ambient
dimension $d$.
\end{corollary}
\begin{proof}
Use \Cref{lem:flatprojection} to reduce to hyperplane cover in
$\mathbb Q^{s+1}$. Enumerate the nonempty affine spans of at most $s+1$ projected input points. For each hyperplane with nonempty trace $T$, an affine basis of $T$ has at most $s+1$ points and spans a listed subspace containing all of $T$. Conversely each listed span extends to a hyperplane, which covers at least the points of the span. Thus the minimum numbers of objects in the two models agree. Each span is given by at most $s+1$ linear equalities in $\mathbb Q^{s+1}$, so \Cref{thm:introgeo} applies. To produce original $s$-flats, extend the spans of the corresponding assigned input points as in \Cref{lem:flatprojection}.
\end{proof}

For $s=1$ and rational coordinates, \Cref{thm:fanoplc} and the projection of \Cref{lem:projection} give the explicit exponent $6/7$. For $s=2$, any improvement for unrestricted plane cover in $\mathbb Q^3$ transfers to arbitrary ambient dimension.

For prescribed flats, extending projected spans arbitrarily could introduce incidences. The way to preserve the candidate indices is to keep each projected span at its own dimension.

\begin{corollary}\label{cor:prescribedflats}
For a supplied indexed family of rational affine $s$-flats in $\mathbb Q^d$, with fixed $s\ge1$ and arbitrary $d>s$, minimum cover and indexed counting by cardinality have running time $2^{(1-\delta_s)n+o(n)}\poly(|I|)$ for some $\delta_s>0$.
\end{corollary}
\begin{proof}
Use the map in \Cref{lem:flatprojection}, which preserves affine independence of sets of at most $s+2$ points. For each nonempty candidate trace $T$ take an affine basis $B$ of $T$ and give its index the region $\aff(\pi(B))$ in dimension $s+1$. Every point of $T$ maps into this region. For $p\notin T$, $p$ lies outside the supplied flat and therefore outside $\aff(B)$. The set $B\cup\{p\}$ is affinely independent, has at most $s+2$ members and stays independent after projection. Thus $\pi(p)\notin\aff(\pi(B))$. Give an empty trace the empty region. This preserves every incidence and every candidate index. The representative subspaces have bounded linear descriptions, so \Cref{thm:introgeo} applies.
\end{proof}

\subparagraph*{Flats in a rationally represented matroid.}
We can also start with a matrix whose columns represent matroid elements.
Rescale each nonzero column so that all of them lie on one affine
hyperplane. In this hyperplane a set of columns of rank $j$ spans an
affine space of dimension $j-1$.

\begin{corollary}\label{cor:matroidflats}
Fix $r\ge2$. Given a rational matrix representing a matroid $M$ on
$n$ elements, one can find a minimum family of flats of $M$, each of
rank at most $r$, whose union is the ground set. The
running time is $2^{(1-\delta_{r-1})n+o(n)}\poly(|I|)$, with the
saving from \Cref{cor:flatambient}, independently of the rank of $M$.
For $r=2$ the running time is $2^{6n/7+o(n)}\poly(|I|)$.
\end{corollary}
\begin{proof}
The empty ground set needs no flat. If the ground set is nonempty and
has rank at most $r$, it is itself an optimal single flat. Otherwise let
$v_e\in\mathbb Q^D$ be the input columns, where $D>r$. Set aside the
zero columns, which are loops and belong to every flat. Choose an integer
$t$ such that the linear functional
$\lambda(x)=\sum_{j=1}^{D}t^{j-1}x_j$ is nonzero on every remaining
column. Each such column excludes at most $D-1$ values of $t$, so
testing $0,\ldots,n(D-1)$ suffices. The powers of $t$ have
$O(1+D\log(nD+2))$ bits. Evaluating the functional and dividing each
column by its value therefore take polynomial bit time.

Put $p_e=v_e/\lambda(v_e)$. These points lie in the affine hyperplane
$H=\{x:\lambda(x)=1\}$, which we identify with $\mathbb Q^{D-1}$ by
dropping the first coordinate. Parallel elements yield the same point,
so we keep one copy of each location for covering. For every nonempty
set $X$ of nonloops,
\[
  \dim\aff\{p_e:e\in X\}=\operatorname{rank}_M(X)-1.
\]
Indeed, let $W$ be the span of the original columns indexed by $X$.
Rescaling the columns preserves $W$, and $W\cap H$ is their affine
span after rescaling, since applying $\lambda$ to a linear combination
of the $p_e$ returns the sum of its coefficients. The restriction of $\lambda$
to $W$ is nonzero, so this slice has dimension $\dim W-1$.

For a matroid flat of rank between one and $r$, the points representing
its nonloops span an affine subspace of dimension at most $r-1$.
Extend that subspace to an $(r-1)$-flat in $H$. A flat containing only loops can be discarded when
covering a matroid of rank greater than $r$. Conversely, for each member
of an affine cover, take the matroid closure of the elements at the
points it covers. Discard empty traces. The identity above shows that
each closure has rank at most $r$. It contains all parallel copies of
the covered points and every loop. Thus the two optima agree, and
linear span tests recover the output flats in the original matrix.
Apply \Cref{cor:flatambient} with $s=r-1$ to the at most $n$ distinct
locations. When $r=2$, apply the rational line-cover bound of
\Cref{thm:introplc}.
\end{proof}

\section*{Acknowledgements}
\noindent
\begin{minipage}[c]{0.66\textwidth}
Fedor V. Fomin and Junqiang Peng were supported by the European
Research Council (ERC) via grant NewPC, reference 101199930.
Views and opinions expressed are however those of the authors only
and do not necessarily reflect those of the European Union or the
European Research Council. Neither the European Union nor the
granting authority can be held responsible for them.
\end{minipage}\hfill
\begin{minipage}[c]{0.3\textwidth}
\includegraphics[width=\linewidth]{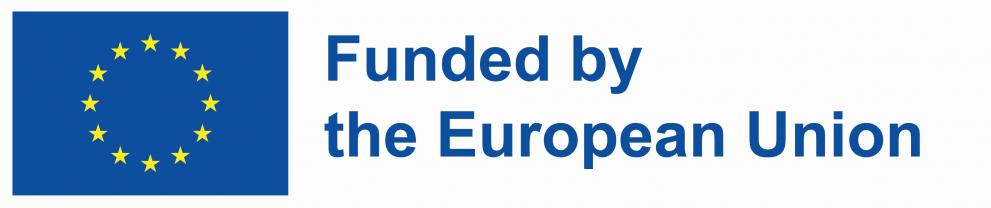}
\end{minipage}

Saket Saurabh acknowledges support from the Anusandhan National Research
Foundation (ANRF), Government of India, through the J. C. Bose Grant
(ANRF/JBG/2026/000288/MS).

\section*{AI Statement}
We used ChatGPT (OpenAI) during the research and preparation of
this manuscript to explore algorithmic ideas, develop and check
mathematical arguments, identify related literature, and assist
with exposition and \LaTeX{} preparation.
The authors take full responsibility for the final manuscript,
including the correctness of all mathematical claims and the
accuracy of the references.

\begingroup\small
\bibliographystyle{plainurl}
\bibliography{references}
\endgroup
\clearpage
\appendix
\section{Integer inputs for matrix products and hyperclique polynomials}\label{app:counts}

\subparagraph*{Integer matrix multiplication.}
The entries in the counting matrices are integers. We explain why the exponent for arithmetic over $\mathbb Q$ \cite{amanov} gives the same limiting exponent for these products in bit operations.
For any fixed $\eta>0$, fix a rational bilinear scheme for multiplying $b$-by-$b$ matrices of rank $r$ with $\log_b r\le\omega+\eta$, using the tensor-rank characterization of $\omega$ \cite{amanov}. Pad to the next power of $b$ and recurse. The depth is $O(\log N)$. Choose a common denominator for the finitely many coefficients of the scheme. At each level, each input linear form increases the numerator length by $O(1)$ and introduces at most a constant factor in a common denominator. The two inputs are multiplied once at the leaves. Each subsequent output combination incurs the same $O(1)$ increase per level. Thus the bit lengths stay within $O(L+\log N)$ for $L$-bit inputs. The fixed scheme uses $O(N^{\omega+\eta}\log N)$ arithmetic operations, each of polynomial bit cost here.

To obtain one deterministic algorithm, enumerate all finite rational bilinear schemes, including ordinary multiplication. Run the verification and multiplication for scheme $i$ in its own simulation. Verify a scheme by comparing all coefficients with those of the matrix product, and allow only verified schemes to return an answer. Schedule simulation $i$, numbered from one, at times $2^{i-1}(2j+1)$ for $j\ge0$. Stop when a simulation returns an answer. Every fixed correct scheme receives a fixed positive share of the simulation steps (up to logarithmic simulation overhead), and its verification cost is constant with respect to $N$. It follows that the exponent on bounded entries is at most $\omega+\eta$ for every fixed $\eta>0$. Applying the signed binary expansion below to the two input matrices keeps the polynomial dependence on input bit length independent of the scheme.

\subparagraph*{Rectangular products.}
For fixed positive integers $u,v,w$ use a
rational bilinear scheme for dimensions $b^u,b^v,b^w$ and recurse on all
three dimensions simultaneously. The same depth, denominator and
bit-length bounds apply as for square products. The rectangular tensor-rank
characterization gives, for each fixed slack, a scheme at exponent
$\omega(u,v,w)$ plus that slack. The enumeration above now checks the
coefficient identities for that fixed rectangular shape. Signed binary
expansion, if needed, uses only a polynomial number of bit-plane products.
For the fixed rational proportions $a,b,c$ of \Cref{lem:unequal-threehole},
take a common denominator $L$ and pad the three dimensions to
$K^{La},K^{Lb},K^{Lc}$ for $K=2^{\lceil n/L\rceil}$. Padding increases each
logarithmic dimension by $O(1)$, and
$\omega(La,Lb,Lc)=L\omega(a,b,c)$ by rescaling the size parameter.
Thus the product in \Cref{lem:unequal-threehole} takes
$2^{\omega(a,b,c)n+o(n)}\poly(|I|)$ time for polynomial-bit entries, where
$|I|$ is the size of the \textsc{Set Cover} instance.

\subparagraph*{Integer hyperclique polynomial evaluation.}
For $q=3$, the trace formula uses the integer matrix products above.
For $q=4$, the generalized counting algorithm in
\cite[Section~2]{chanitakuramayu} reduces evaluation to rectangular
matrix multiplication. Its auxiliary rational coefficients have a
common denominator and polylogarithmic bit length
\cite[Lemma~2.4]{chanitakuramayu}. Clearing that denominator in the
final weighted sum and using exact matrix multiplication gives bit
complexity $s^{3.957+o(1)}$ on entries in $\{0,1\}$.
For each fixed $q\ge5$, \cite[Theorem~2.1]{fischer} uses
$O(\log s)$-bit words for polynomially bounded integer inputs, giving
the stated exponent up to polylogarithmic overhead in the bit model.

To extend these bounds to signed $L$-bit entries, write each input array
$A^{(i)}$ as $\sum_{b=0}^{L-1}2^b(A_{b,+}^{(i)}-A_{b,-}^{(i)})$.
The two $0/1$ arrays $A_{b,+}^{(i)}$ and $A_{b,-}^{(i)}$ record the
$b$th bits of the entrywise positive and negative parts, respectively.
By multilinearity, the exact result is a weighted sum of at most
$(2L)^q$ evaluations on $0/1$ arrays. Choosing bit $b_i$ from each
input gives a weight of magnitude $2^{b_1+\cdots+b_q}$, with a minus
sign for each negative part chosen. Each evaluation on $0/1$ arrays
has magnitude at most $s^q$, so every partial sum has
$O(qL+q\log s+q\log(L+1))$ bits. Since $q$ is fixed, the expansion
adds a factor polynomial in $L$ and $\log s$, and the latter is
absorbed into $s^{o(1)}$.

\section{Finding the blocks from rational coordinates}\label{app:rational-blocks}
We use the parameters from the proof of \Cref{thm:introgeo}. In particular, $r$ is fixed, $t=\lfloor n/r\rfloor$, and we consider the case $n\ge 4r$.

Given binary-encoded rational points and the candidate traces, we find
the blocks by enumerating the sets that containing simplices can cut
out on the lifted input. We then assign points to these sets and test
the hole condition. When the sets have binary-encoded rational
descriptions, the traces are obtained by evaluating the supplied
polynomial signs.

\emph{Enumerating traces.} Let $Y$ be the lifted point set constructed
in the proof of \Cref{lem:contacts}. List the traces on $Y$ of open
halfspaces and affine hyperplanes in $\R^m$. This list has polynomial size and is
constructible in polynomial bit time for fixed $m$. Indeed, for a
form $f(x)=v\cdot x+c$, each $y\in Y$ defines a linear form
$v\cdot y+c$ in the $m+1$ unknown coefficients. Enumerate its three
possible signs successively over the points, extending only feasible
prefixes. For feasibility, require the value to be zero, at least one,
or at most minus one as indicated. A solution of the strict sign
conditions scales to satisfy these inequalities because there are
finitely many nonzero evaluations. With only zeros the zero form is
allowed. Rational linear programming therefore decides each test in
polynomial bit time.

At every prefix the feasible patterns are faces
of an arrangement in fixed dimension $m+1$, including its
lower-dimensional faces. To bound their number, choose at most $m+1$
independent equalities spanning the equalities of a face. In their
common subspace choose a chamber of the remaining hyperplanes that
do not contain the subspace. An arrangement of $h$ hyperplanes in
dimension $k$ has at most $\sum_{j=0}^k\binom hj$ chambers: adding a
hyperplane splits at most the number of chambers in its induced
arrangement in dimension $k-1$. Both choices thus have polynomially
many possibilities. This also proves the required bound for the
prefix enumeration.

Next we list the possible simplex traces. Each relatively open simplex
in \Cref{thm:partition} is the relative interior of a face of a cell
defined by at most $m+1$ closed halfspaces. To describe the relative
interior, make the constraints that are tight throughout the face
equalities and the others strict inequalities. Thus every simplex trace
is an intersection of at most $m+1$ entries of the trace list. We
enumerate all such intersections.

\emph{Assigning points.} For each integer $q\in[r/2,2r]$, try all ordered $q$-tuples of these
sets $T_1,\ldots,T_q$. Assign each point of $Y$ to one set $T_i$ containing it
so that every part has between $t$ and $2t$ points. This is a bipartite
flow feasibility test with one unit per point, unit point-to-part arcs,
and lower and upper capacities $t,2t$ on the part-to-sink arcs.
Integer capacities give an integral assignment whenever feasible.

\emph{Checking the hole.} For any assignment found, inspect the resulting
disjoint blocks and test whether every non-rich candidate misses a block. Return the first
passing assignment and trim its blocks to size $t$.

It suffices to compute one feasible flow per tuple. The list includes
the tuple $T_i=Y\cap\Delta_i$ from the construction in the proof of
\Cref{lem:contacts}. Its original blocks give a feasible flow.
Every other feasible assignment on this
same tuple still puts each assigned block inside its corresponding
$\Delta_i$. The crossing bound belongs to the simplices, and every
assigned block still has size at least $t$. Thus the proof of
\Cref{lem:contacts} applies to \emph{every} feasible assignment on
this tuple, and it passes the avoidance test. Any earlier tuple that
passes already supplies the required hole. Since $q,m$ are fixed,
the whole search is polynomial in the binary input length.

\end{document}